\documentclass[journal,letterpaper]{IEEEtran}

\usepackage[T1]{fontenc}
\usepackage{tgtermes}

\usepackage{amsmath,amsthm,amssymb,mathtools,cases}

\usepackage{newtxmath}

\usepackage{bm}
\usepackage{mathrsfs}
\usepackage{upgreek}

\newcommand{\symcal}[1]{\mathcal{#1}}
\newcommand{\symbfcal}[1]{\bm{\mathcal{#1}}}
\newcommand{\symbf}[1]{\bm{\mathrm{#1}}}
\newcommand{\symbfit}[1]{\bm{#1}}
\newcommand{\symbb}[1]{\mathbb{#1}}

\usepackage{cite}
\usepackage{url}

\usepackage{graphicx}
\usepackage{xcolor}
\usepackage{url}

\usepackage{pgfplots}
\pgfplotsset{compat=1.18}
\usetikzlibrary{
  tikzmark,
  calc,
  arrows,
  chains,
  decorations.pathreplacing,
  decorations.pathmorphing,
  shapes,
  matrix,
}

\usepackage{algpseudocode}
\makeatletter
\renewcommand{\ALG@beginalgorithmic}{\footnotesize}

\algrenewcommand{\algorithmicrequire}{\textbf{Input:}}
\algrenewcommand{\algorithmicensure}{\textbf{Output:}}

\algrenewcommand{\algorithmiccomment}[1]{%
  \hfill{\footnotesize\ttfamily /* #1 */}%
}

\algnewcommand{\LineComment}[1]{%
  \Statex \hskip\ALG@thistlm {\footnotesize\ttfamily /* #1 */}%
}

\algnewcommand{\LineCommentAfterFunction}[1]{%
  \Statex \hskip\ALG@tlm {\footnotesize\ttfamily /* #1 */}%
}

\algnewcommand{\LongEq}[1]{%
  \State \parbox[t]{\dimexpr \linewidth - \ALG@thistlm}{#1}%
}

\makeatother

\usepackage[caption=false,font=footnotesize,labelformat=simple]{subfig}

\usepackage[inline]{enumitem}
\usepackage{etoolbox}
\usepackage{xspace}
\usepackage{siunitx}

\usepackage[hidelinks]{hyperref}

\newcommand{\Real}{\symbb{R}}
\newcommand{\Complex}{\symbb{C}}
\newcommand\given{{\mathbin{}\mid\mathbin{}}}
\newcommand\vect[1]{\symbf{#1}}
\newcommand\grvect[1]{\symbfit{#1}}

\newcommand\SetSymbol[1][]{
  \nonscript\,#1\vert \allowbreak \nonscript\,\mathopen{}}
\DeclarePairedDelimiterX\Set[1]{\lbrace}{\rbrace}%
{ \renewcommand\given{\SetSymbol[\delimsize]} #1 }
\DeclarePairedDelimiterX\innerp[2]{\langle}{\rangle}{#1
  \mathop{}\delimsize\vert\mathop{} #2}
\DeclarePairedDelimiterX\norm[1]\lVert\rVert{\ifblank{#1}{\:\cdot\:}{#1}}

\DeclareMathOperator{\diag}{diag}
\DeclareMathOperator{\expect}{\mathbb{E}}
\DeclareMathOperator{\Id}{Id}
\DeclareMathOperator*{\Argmin}{arg\,min}
\DeclareMathOperator*{\Argmax}{arg\,max}
\DeclareMathOperator{\Vect}{vec}

\newcommand*{\hermconj}{\mathsf{H}}

\usepackage{stackengine}
\stackMath

\usepackage[capitalize]{cleveref}

\newtheoremstyle{mystyle}%
  {\topsep}{\topsep}%
  {\normalfont}%
  {}%
  {\normalfont\bfseries}%
  {.}%
  {1ex}%
  {\thmname{#1}\thmnumber{ #2}\thmnote{ {\mdseries(#3)}}}%

\theoremstyle{mystyle}

\newtheorem{thm}{Theorem}
\newtheorem{assumption}[thm]{Assumption}
\newtheorem{prop}[thm]{Proposition}
\newtheorem{algo}{Algorithm}
\newtheorem*{contributions}{Contributions}

\crefname{thm}{Theorem}{Theorems}
\crefname{prop}{Proposition}{Propositions}
\crefname{assumption}{Assumption}{Assumptions}
\crefname{contributions}{Contributions}{Contributions}
\crefname{algo}{Algorithm}{Algorithms}
\crefname{appendix}{Appendix}{Appendices}
\crefname{figure}{Fig.}{Figs.}
\crefname{section}{Section}{Sections}

\crefname{contriblisti}{Contribution}{Contributions}

\newlist{contriblist}{enumerate}{1}
\setlist[contriblist]{label=\textbf{(\arabic{*})},
  ref=(\arabic{*}), noitemsep}

\allowdisplaybreaks
\usepackage{array,booktabs}
\usepackage{orcidlink}
\usetikzlibrary{arrows.meta,patterns}
\newcolumntype{R}[1]{>{\raggedright\arraybackslash}p{#1}}

\newcommand{\tY}{\symbfcal{Y}}
\newcommand{\tYm}{\bar{\tY}}
\newcommand{\tF}{\symbfcal{F}}
\newcommand{\tX}{\symbfcal{X}}
\newcommand{\tC}{\symbfcal{C}}
\newcommand{\tZ}{\symbfcal{Z}}
\newcommand{\tD}{\symbfcal{D}}
\newcommand{\mU}{\vect{U}}
\newcommand{\mF}{\vect{F}}
\newcommand{\Uop}{\symcal{U}}
\newcommand{\ones}{\vect{1}}
\newcommand{\Hard}{\symcal{H}}
\newcommand{\Om}{\Omega}
\DeclareMathOperator{\re}{Re}
\DeclareMathOperator{\Tr}{Tr}

\makeatletter
\newcommand{\algobody}{\mbox{}\par\nobreak\vskip 1.5pt\hrule height 0.4pt\vskip 1.5pt\@beginparpenalty\@M}
\newenvironment{algobox}
  {\begin{figure}[!t]\hrule height 0.8pt\vskip 2pt}
  {\par\vskip -\topsep\vskip 2pt\hrule height 0.8pt\end{figure}}
\makeatother
\newtheoremstyle{algostyle}%
  {\topsep}{\topsep}{\normalfont}{}{\normalfont\bfseries}{.}{1ex}%
  {\thmname{#1}\thmnumber{ #2}\thmnote{ {\mdseries #3}}}
\theoremstyle{algostyle}
\newtheorem{algonamed}[algo]{Algorithm}
\theoremstyle{mystyle}

\crefname{algonamed}{Algorithm}{Algorithms}
\Crefname{algonamed}{Algorithm}{Algorithms}

\definecolor{fixedfill}{HTML}{DCE6F2}
\definecolor{fixedline}{HTML}{2D4C73}
\definecolor{trainfill}{HTML}{F6DEDE}
\definecolor{trainline}{HTML}{9C3030}
\definecolor{wirecol}{HTML}{7A8BA3}

\newcommand{\PanelSlice}{22}
\newcommand{\PanelS}{10\%}
\newcommand{\PanelFrame}{64}
\newcommand{\DimX}{53}
\newcommand{\DimY}{64}
\newcommand{\DimZ}{52}
\newcommand{\KLow}{|\Om|/64}
\newcommand{\KHigh}{2|\Om|}
\newcommand{\KGridN}{8}
\newcommand{\DctFluctTen}{0.87}
\newcommand{\DftFluctTen}{0.91}
\newcommand{\DctPadFluctTen}{0.74}
\newcommand{\QftFluctTen}{0.77}
\newcommand{\DctFluctThirty}{0.35}
\newcommand{\DftFluctThirty}{0.33}
\newcommand{\DctPadFluctThirty}{0.21}
\newcommand{\QftFluctThirty}{0.22}
\newcommand{\DctFluctFifty}{0.12}
\newcommand{\DftFluctFifty}{0.17}
\newcommand{\DctPadFluctFifty}{0.09}
\newcommand{\QftFluctFifty}{0.12}
\newcommand{\FluctOutsideRankSixteen}{32\%}
\newcommand{\QftKDraw}{|\Om|/2}
\newcommand{\PadSide}{64}
\newcommand{\SpaceQubits}{6}
\newcommand{\ColQubits}{7}
\newcommand{\DftScanNeedNN}{0.01\%}
\newcommand{\DftFluctNeedNN}{19\%}
\newcommand{\DftFluctShareHalfTen}{91\%}
\newcommand{\CmpTrainedScansSeen}{12}
\newcommand{\CmpCobreRemovedLow}{4}
\newcommand{\CmpCobreRemovedHigh}{10}
\newcommand{\CmpCobreScrubbed}{13}
\newcommand{\CmpScansCobreAdded}{12}
\newcommand{\CmpScansCobre}{16}
\newcommand{\CmpScansNiak}{16}
\newcommand{\CmpScansCpac}{16}
\newcommand{\CmpTctvFluctCobreTen}{0.514}
\newcommand{\CmpTctvNrmseCobreTen}{4.80}
\newcommand{\CmpDctBelowCobreTen}{16}
\newcommand{\CmpDctOverLowrankCobreTen}{0.87}
\newcommand{\CmpTctvFluctCobreThirty}{0.215}
\newcommand{\CmpTctvNrmseCobreThirty}{1.76}
\newcommand{\CmpDctBelowCobreThirty}{15}
\newcommand{\CmpDctOverLowrankCobreThirty}{0.66}
\newcommand{\CmpTctvFluctCobreFifty}{0.111}
\newcommand{\CmpTctvNrmseCobreFifty}{0.77}
\newcommand{\CmpDctBelowCobreFifty}{16}
\newcommand{\CmpDctOverLowrankCobreFifty}{0.64}
\newcommand{\CmpDctBelowNiakTen}{15}
\newcommand{\CmpDctOverLowrankNiakTen}{0.93}
\newcommand{\CmpDctBelowNiakThirty}{15}
\newcommand{\CmpDctOverLowrankNiakThirty}{0.81}
\newcommand{\CmpDctBelowNiakFifty}{16}
\newcommand{\CmpDctOverLowrankNiakFifty}{0.69}
\newcommand{\CmpLadderDropCobreLow}{10}
\newcommand{\CmpLadderDropCobreHigh}{17}
\newcommand{\CmpLadderDropNiakLow}{5}
\newcommand{\CmpLadderDropNiakHigh}{8}
\newcommand{\TrainN}{5}
\newcommand{\TrainSteps}{400}
\newcommand{\TrainRate}{0.01}
\newcommand{\SweepsPhases}{100}
\newcommand{\SweepsDense}{20}
\newcommand{\SweepsGates}{150}
\newcommand{\BoundCells}{156}
\newcommand{\BoundClasses}{4}
\newcommand{\BoundScansCobre}{4}
\newcommand{\BoundScoredCobre}{16}
\newcommand{\BoundScansNiak}{9}
\newcommand{\BoundScoredNiak}{16}
\newcommand{\BoundRatioLow}{2.0}
\newcommand{\BoundRatioHigh}{7.9}
\newcommand{\AlphaLow}{0.030}
\newcommand{\AlphaHigh}{0.241}
\newcommand{\BoundPairs}{234}
\newcommand{\BoundPairsAgree}{213}

\title{Unfreezing Fast Transforms:\\ Trainable Quantum Circuits for Tensor Completion}

\author{Shiwen~An\,\orcidlink{0000-0002-4727-2906}\qquad
  Konstantinos~Slavakis\,\orcidlink{0000-0002-3370-3154}%
  \thanks{S.~An and K.~Slavakis are with the Institute of Science Tokyo, Department of Information
    and Communications Engineering, Yokohama Campus, 226-8502 Japan (e-mail:
    an.s.0e57@m.isct.ac.jp; slavakis@ict.eng.isct.ac.jp).}%
}

\begin{document}
\makeatletter
\let\savedmaketitle\maketitle
\let\saved@maketitle\@maketitle
\makeatother
\maketitle

\begin{abstract}
This paper trains the gates of fast-transform circuits and uses the resulting unitary transforms as
sparsifying bases for tensor completion. Algebraic signal processing derives fast algorithms, of
complexity $O(N\log N)$ for size $N$, for classical transforms such as the discrete Fourier and
cosine transforms. Written on the binary digits of the index, such an algorithm is a quantum
circuit, a product of $2\times2$ and $4\times4$ unitary gates; keeping the arrangement and training
the gates gives a unitary transform with $O(\log^2N)$ parameters. Two arrangements are studied,
those of the discrete Fourier transform and of the type-IV discrete cosine transform, on
resting-state functional magnetic resonance imaging scans, four-way tensors. A scan is modeled as
sparse under one such transform per mode, and iterative hard thresholding fills its missing entries
with no further regularizer. The gates are unfrozen in stages: first the angles of the
controlled-phase gates, then every gate. Each transform is trained once, on five subjects of a
dataset, by alternating minimization with closed-form updates or, for the angles, by Adam, and is
applied unchanged to unseen subjects. Every method runs on the same masks at an operating point
chosen without the ground truth. On two spatially smoothed datasets, every trained circuit completes
unseen subjects better than the untrained one. With three tenths or half of the entries observed,
the best circuit matches or leads every low-rank model and a supervised 3-D U-Net; with one tenth,
a low-rank model with a smoothness prior leads, as does the U-Net on one dataset.
\end{abstract}


\section{Introduction}
\label{sec:intro}
Tensor completion fills the missing entries of a multiway array by assuming that the
completed tensor is simple in some domain. The assumption may be low rank, sparsity under a
fixed or learned transform, or a representation learned end-to-end by a neural network. This
paper takes the second route. Transform learning fits a transform in which the data are
sparse~\cite{ravishankar2013learning,ravishankar2015l0}, often with one factor per
mode~\cite{sezer2011separable,huang2019orthogonal}. Completion first used this idea through
the tubal rank, with a discrete Fourier transform (DFT) along one mode~\cite{zhang2017tsvd}, and
later work allowed any invertible transform~\cite{kernfeld2015tensor}, other
unitaries~\cite{song2020robust}, or a transform learned from the tensor
itself~\cite{kong2021qrank,wu2024salts,peng2025atnn}, which in~\cite{xie2018kbr} is one orthogonal
matrix per mode, updated inside the solver together with a low-rank term. Deep networks such as the U-Net are the
end-to-end alternative~\cite{zhao2020deep,cicek2016unet}. In transform-based completion, the
transform is usually either fixed in advance or refitted to each tensor. Neither choice guarantees
a better completion, because the error is bounded by the distance of the coefficients from
sparsity only up to a factor that the observed entries set, so that a transform that sparsifies
better need not complete better~(\cref{thm:bound}). Butterfly factorizations learn a fast algorithm for one linear
transform~\cite{dao2019butterfly}, but to the best of the authors' knowledge, what is missing is a
transform that keeps that structure yet is trained once for many tensors. Such a transform raises
the question of which basis for transform learning is the best for tensor completion.

The transforms of this paper are quantum-inspired, in that each is built as a quantum circuit and
run on classical hardware, where a quantum circuit is a tensor network that a classical computer
contracts~\cite{markov2008simulating,chen2023qft}. The construction of such a circuit begins with a
fast transform, such as the fast Fourier transform (FFT)~\cite{cooley1965fft} or the algorithms of
the same Cooley--Tukey type that algebraic signal processing derives for the discrete cosine
transform (DCT)~\cite{puschel2008foundation,puschel2003ctdct,puschel2008asp}. Written on the binary
digits of the index, the radix-2 FFT is the circuit of the quantum Fourier transform
(QFT)~\cite{nielsen2010quantum,camps2021qft}, and the DCT of type~IV (DCT-IV) has quantum circuits
as well~\cite{klappenecker2001dct}, the one used here being that of~\cite{an2026compression}. The
same view has precedents beyond these two transforms, since wavelet transforms have been written
as quantum
circuits~\cite{fijany1999wavelets,evenbly2016wavelets,evenbly2018wavelets,mccord2022wavelets} and
tensor networks came to large-scale data analysis~\cite{cichocki2016tensor} from quantum many-body
physics~\cite{orus2014practical}. Together these results suggest treating a fast transform as a
quantum circuit of small unitary gates. Because a gate may be any unitary matrix of its size, the
circuit construction provides a bridge between a fixed fast transform and transform learning with
arbitrary parameters, and the question above becomes which quantum circuit structure can serve as
the best basis for transform learning.

The construction and selection of quantum circuits are studied on resting-state functional magnetic
resonance imaging (fMRI), where a
scan is a four-way tensor of space and time~\cite{bellec2015cobre}. Low-rank completion has been
applied to such scans~\cite{belyaeva2021access,nguyen2026krettah}, but the fluctuation about the
mean image, which analysis uses, is far from low rank~(\cref{sec:ablations}), so that low rank alone
does not guide the selection of a suitable completion method. This paper extends the
image-inpainting conference study of~\cite{an2026inpainting} to four-way tensors, and makes
three contributions:

\begin{contributions}
\begin{contriblist}
\item A family of trainable quantum circuits is introduced for tensor completion. Built on the
  isometric tensor networks of~\cite{an2026compression}, it ranges from the fixed QFT and DCT-IV to
  circuits whose every gate is trained, and it is compared with a dense unitary per mode as the
  unstructured reference. The number of parameters of a circuit grows only polylogarithmically
  with the mode sizes, whereas that of a dense unitary grows quadratically.
\item A training framework is built on a surrogate of the completion error, with alternating
  minimization and Adam as its optimizers, and the trained circuit serves as the basis of the
  iterative hard thresholding solver. The training comes with an ablation of the gate-freeing
  strategy, in which no gate is trained, only the angles of the controlled-phase gates are
  trained, or every gate is freed~(\cref{sec:subjects}). The framework is supported by a descent
  guarantee for the alternating minimization~(\cref{prop:nesting}) and a bound on the error at the
  hidden entries~(\cref{thm:bound}).
\item The first cross-subject learned transforms for entry-wise fMRI completion are presented.
  Each transform is trained once on five subjects of its dataset and applied unchanged to unseen
  subjects and sites. They are evaluated on COBRE and ABIDE against low-rank models and a
  supervised 3-D U-Net~\cite{cicek2016unet}~(\cref{sec:results}).
\end{contriblist}
\end{contributions}

\Cref{sec:problem} defines the problem, \cref{sec:transforms} the transforms, \cref{sec:model}
the model and solver, and \cref{sec:learning} the training of the transforms, which
\cref{sec:analysis} analyzes.
\Cref{sec:results} gives the experiments, and
\cref{sec:conclusion} concludes.
\section{The Problem}
\label{sec:problem}
The problem of this paper is a learning problem for tensor completion. Fully observed training
tensors of a population are given, whereas a new tensor of the same population is observed only on
a random subset of its entries. The hidden entries of the new tensor are filled by a completion
method that takes a transform as an input, and the transform sought is the one that is learned
once from the training tensors and gives the smallest expected error at the hidden entries. The
rest of this section makes each term of this statement precise.

\subsection{Tensor Completion}
Following~\cite{kolda2009tensor,nguyen2026krettah}, tensors are bold calligraphic, matrices and
vectors bold upright, and scalars italic. Let \(\tY\in\Real^{N_1\times\cdots\times N_M}\) be the
tensor to be completed, with entry \(\tY(\vect{i})\) at the multi-index
\(\vect{i}=(i_1,\ldots,i_M)\). Its order is \(M\), its modes are \(m=1,\ldots,M\), and mode \(m\)
has size \(N_m\), so \(i_m\in\{1,\ldots,N_m\}\). A mode-\(m\) fiber is the vector obtained by
fixing every index except \(i_m\). The Frobenius norm is \(\norm{\cdot}\), and \(\norm{\cdot}_0\)
is the number of nonzero entries. The Hermitian transpose is \((\cdot)^{\hermconj}\), the
transpose \((\cdot)^\top\), \(\Tr(\cdot)\) the trace, \(\otimes\) the Kronecker product, and
\(\ones\) the all-ones vector,
and \(\re\) denotes the real part.

The mask \(\Om\) is the set of observed multi-indices of \(\tY\), and its complement \(\Om^c\) is
the set of hidden ones. The number of observed entries is \(|\Om|\). Each entry is observed with
probability \(s\in(0,1]\), so that the observed fraction \(|\Om|/\prod_mN_m\) is \(s\) in
expectation~(\cref{ass:mar}). For a tensor \(\tX\) of these sizes, the sampling map \(P_\Om\)
keeps the entries indexed by \(\Om\):
\begin{equation}
  P_\Om(\tX)(\vect{i}):=
  \begin{cases}
    \tX(\vect{i}), & \vect{i}\in\Om,\\
    0, & \vect{i}\in\Om^c.
  \end{cases}
  \label{eq:sampling}
\end{equation}
Given \(P_\Om(\tY)\) and \(\Om\), a completion
\(\hat{\tX}\in\Real^{N_1\times\cdots\times N_M}\) is sought that agrees with the data and has a small
hidden error:
\begin{equation}
  P_\Om(\hat{\tX})=P_\Om(\tY),\quad
  \varepsilon(\hat{\tX}):=\norm{P_{\Om^c}(\hat{\tX}-\tY)}.
  \label{eq:task}
\end{equation}
For such a completion, \(P_\Om(\hat{\tX}-\tY)=0\), so
\(\varepsilon(\hat{\tX})=\norm{\hat{\tX}-\tY}\).

\begin{figure*}[!t]
\centering
\begin{tikzpicture}[x=1mm,y=1mm,line cap=round,line join=round,
  lab/.style={font=\footnotesize},
  dim/.style={font=\scriptsize,inner sep=0.8pt},
  wire/.style={draw=wirecol,line width=0.45pt},
  hbox/.style={draw=fixedline,line width=0.6pt,fill=fixedfill,rounded corners=1pt,
    minimum width=3.8mm,minimum height=3mm,inner sep=0pt,font=\scriptsize},
  fbox/.style={hbox,minimum width=4.4mm},
  pbox/.style={draw=trainline,line width=0.6pt,fill=trainfill,rounded corners=1pt,
    minimum width=4.4mm,minimum height=3mm,inner sep=0pt,font=\scriptsize},
  gbox/.style={pbox,minimum width=3.8mm},
  refbox/.style={draw=black!55,dashed,line width=0.6pt,fill=black!6,rounded corners=1pt,inner sep=0pt}]
\pgfmathsetmacro{\vs}{4.8}
\def\ty{2.6}\def\ny{2.4}%
\newcommand{\modewires}[3]{%
  \node[lab,anchor=south west] at (0.5,\ty) {#2};
  \foreach \i/\r in {1/3,2/2,3/1} {
    \draw[wire] (4.5,{-(\i-1)*\vs}) -- (#1,{-(\i-1)*\vs});
    \node[dim,anchor=east] at (4.2,{-(\i-1)*\vs}) {$\i$};
    \node[dim,anchor=west] at (#1+0.3,{-(\i-1)*\vs}) {$\r$};
  }
  \node[dim,anchor=north west] at (0.5,{-2*\vs-\ny}) {#3};}
\newcommand{\hadamards}[2]{%
  \foreach \c/\w in {7.5/0,23.7/1,34.3/2} {\node[#1] at (\c,{-\w*\vs}) {#2};}}
\newcommand{\phases}[2]{%
  \foreach \c/\a/\b in {12.8/0/1,18.4/0/2,29/1/2} {
    \draw[#2,line width=0.6pt] (\c,{-\a*\vs}) -- (\c,{-\b*\vs});
    \fill[#2] (\c,{-\a*\vs}) circle (0.55);
    \node[#1] at (\c,{-\b*\vs}) {$\grvect{\Phi}$};}}
\begin{scope}
  \modewires{37}{(a) the DFT, $\grvect{\theta}=\grvect{\theta}_0$}{nothing free}
  \hadamards{hbox}{$\vect{H}$}\phases{fbox}{fixedline}
\end{scope}
\node at (43.5,{-\vs}) {$\subset$};
\begin{scope}[shift={(46,0)}]
  \modewires{37}{(b) trained phases}{$n(n-1)/2$ phases}
  \hadamards{hbox}{$\vect{H}$}\phases{pbox}{trainline}
\end{scope}
\node at (89.5,{-\vs}) {$\subset$};
\begin{scope}[shift={(92,0)}]
  \modewires{37}{(c) freed gates}{$4n(2n-1)$ real parameters}
  \hadamards{gbox}{$\vect{G}$}
  \foreach \c/\a/\b in {12.8/0/1,18.4/0/2,29/1/2} {
    \draw[trainline,line width=0.6pt] (\c,{-\a*\vs}) -- (\c,{-\b*\vs});
    \node[gbox] at (\c,{-\a*\vs}) {$\vect{G}$};
    \node[gbox] at (\c,{-\b*\vs}) {$\vect{G}$};}
\end{scope}
\node[black!55] at (135.5,{-\vs}) {$\subset$};%
\begin{scope}[shift={(138,0)}]
  \modewires{27}{(d) dense reference}{$4^n$ real parameters}
  \node[refbox,minimum width=14mm,minimum height={(2*\vs+3)*1mm},font=\footnotesize] at (15.75,{-\vs}) {$\mU_m$};
\end{scope}
\pgfmathsetmacro{\pc}{4.4}
\pgfmathsetmacro{\xo}{7.0}
\tikzset{rbox/.style={hbox,minimum width=3.9mm,font=\tiny},
  rtrain/.style={pbox,minimum width=3.9mm,font=\tiny},
  cross/.style={circle,draw=fixedline,line width=0.6pt,fill=white,minimum size=2.4mm,inner sep=0pt,
    path picture={\draw[fixedline,line width=0.6pt]
      (path picture bounding box.north) -- (path picture bounding box.south)
      (path picture bounding box.west) -- (path picture bounding box.east);}},
  tall/.style={hbox,minimum width=7mm,minimum height={(2*\vs+3)*1mm},font=\scriptsize},
  low/.style={hbox,minimum width=7mm,minimum height={(\vs+3)*1mm},font=\scriptsize},
  grp/.style={font=\tiny,inner sep=0.5pt,anchor=south}}
\newcommand{\gcol}[1]{\pgfmathsetmacro{\xx}{\xo+(#1-1)*\pc}}
\newcommand{\dctgates}[2]{%
  \foreach \c/\a/\b in {1/0/1,2/0/2,6/0/1,7/0/2,8/1/2,11/1/2} {\gcol{\c}
    \draw[fixedline,line width=0.6pt] (\xx,{-\a*\vs}) -- (\xx,{-\b*\vs});
    \fill[fixedline] (\xx,{-\a*\vs}) circle (0.55);
    \node[cross] at (\xx,{-\b*\vs}) {};}
  \foreach \c/\w in {3/0,9/1,12/2} {\gcol{\c}\node[#1] at (\xx,{-\w*\vs}) {$\vect{R}_y$};}
  \foreach \c/\a/\b in {4/2/0,5/1/0,10/2/1} {\gcol{\c}
    \draw[#2,line width=0.6pt] (\xx,{-\a*\vs}) -- (\xx,{-\b*\vs});
    \fill[#2] (\xx,{-\a*\vs}) circle (0.55);
    \node[#1] at (\xx,{-\b*\vs}) {$\vect{R}_y$};}
  \foreach \c/\a/\b in {14/1/2,16/0/1} {\gcol{\c}
    \draw[fixedline,line width=0.6pt] (\xx,{-\a*\vs}) -- (\xx,{-\b*\vs});
    \fill[fixedline] (\xx,{-\a*\vs}) circle (0.55);
    \fill[fixedline] (\xx,{-\b*\vs}) circle (0.55);}
  \foreach \c/\w in {13/2,15/1,17/0} {\gcol{\c}\node[rbox] at (\xx,{-\w*\vs}) {$\vect{H}$};}}
\newcommand{\dctfreed}{%
  \foreach \c/\w in {3/0,9/1,12/2,13/2,15/1,17/0} {\gcol{\c}\node[gbox] at (\xx,{-\w*\vs}) {$\vect{G}$};}
  \foreach \c/\a/\b in {1/0/1,2/0/2,4/0/2,5/0/1,6/0/1,7/0/2,8/1/2,10/1/2,11/1/2,14/1/2,16/0/1} {\gcol{\c}
    \draw[trainline,line width=0.6pt] (\xx,{-\a*\vs}) -- (\xx,{-\b*\vs});
    \node[gbox] at (\xx,{-\a*\vs}) {$\vect{G}$};
    \node[gbox] at (\xx,{-\b*\vs}) {$\vect{G}$};}}
\newcommand{\grp}[3]{%
  \pgfmathsetmacro{\xa}{\xo+(#1-1)*\pc-1.9}\pgfmathsetmacro{\xb}{\xo+(#2-1)*\pc+1.9}
  \draw[black!55,line width=0.4pt] (\xa,2.3) -- (\xb,2.3);
  \node[grp] at ({(\xa+\xb)/2},2.4) {#3};}
\begin{scope}[shift={(0,-27)}]
  \node[lab,anchor=south west] at (0.5,5.6) {(e) one radix-2 level};
  \foreach \i in {1,2,3} {
    \draw[wire] (4.5,{-(\i-1)*\vs}) -- (19,{-(\i-1)*\vs});
    \draw[wire] (27,{-(\i-1)*\vs}) -- (81,{-(\i-1)*\vs});
    \node[dim,anchor=east] at (4.2,{-(\i-1)*\vs}) {$\i$};}
  \node[tall,minimum width=9mm] at (11.5,{-\vs}) {$\vect{C}_8^{\mathrm{IV}}$};
  \node at (23,{-\vs}) {$=$};
  \node[tall] at (32.5,{-\vs}) {$\vect{Q}_8$};
  \node[tall] at (42,{-\vs}) {$\vect{A}_8$};
  \draw[fixedline,line width=0.6pt] (51.5,0) -- (51.5,{-\vs});
  \fill[fixedline] (51.5,0) circle (0.55);
  \node[low] at (51.5,{-1.5*\vs}) {$\vect{R}_4$};
  \node[low,minimum width=8mm] at (61.5,{-1.5*\vs}) {$\vect{C}_4^{\mathrm{IV}}$};
  \draw[fixedline,line width=0.6pt] (71,0) -- (71,{-\vs});
  \fill[fixedline] (71,0) circle (0.55);
  \node[low] at (71,{-1.5*\vs}) {$\vect{D}_4$};
  \node[hbox] at (77.5,0) {$\vect{H}$};
  \node[dim,anchor=north west] at (0.5,{-2*\vs-3.4}) {up to the output order};
\end{scope}
\node at (87.5,{-27-\vs}) {$=$};
\begin{scope}[shift={(91,-27)}]
  \def\ty{5.6}\def\ny{5.0}
  \modewires{81}{(f) the DCT-IV at its fast-transform angles}{nothing free; angles: $\pi/16$, $\pi/8$, $\pi/4$ on wire 1; $\pi/8$, $\pi/4$ on wire 2; $\pi/4$ on wire 3}
  \dctgates{rbox}{fixedline}
  \grp{1}{2}{$\vect{Q}_8$}\grp{3}{5}{$\vect{A}_8$}\grp{6}{7}{$\vect{R}_4$}\grp{16}{16}{$\vect{D}_4$}\grp{17}{17}{$\vect{H}$}
  \gcol{8}\pgfmathsetmacro{\xa}{\xx-2.5}\gcol{15}\pgfmathsetmacro{\xb}{\xx+2.5}
  \draw[black!55,dashed,line width=0.4pt,rounded corners=1pt] (\xa,-2.6) rectangle (\xb,{-2*\vs-4.6});
  \node[grp,anchor=south west] at (\xa+5.2,{-2*\vs-4.5}) {$\vect{C}_4^{\mathrm{IV}}$};
  \gcol{12}\pgfmathsetmacro{\xa}{\xx-2.3}\gcol{13}\pgfmathsetmacro{\xb}{\xx+2.3}
  \draw[black!55,densely dotted,line width=0.5pt,rounded corners=1pt] (\xa,{-2*\vs+1.9}) rectangle (\xb,{-2*\vs-1.9});
  \node[grp,anchor=north] at ({(\xa+\xb)/2},{-2*\vs-1.9}) {$\vect{C}_2^{\mathrm{IV}}$};
\end{scope}
\begin{scope}[shift={(0,-53)}]
  \modewires{81}{(g) free angles}{$n(n+1)/2$ angles; (f) $\subset$ (g)}
  \dctgates{rtrain}{trainline}
\end{scope}
\node at (87.5,{-53-\vs}) {$\subset$};
\begin{scope}[shift={(91,-53)}]
  \modewires{81}{(h) freed gates}{$24n^2-16$ real parameters; (c) $\subset$ (h)}
  \dctfreed
\end{scope}
\end{tikzpicture}
\caption{The classes of the family on one mode and the reference, at \(n=3\) wires in the style
of~\cite{an2026inpainting}; blue is fixed, red trained. The number at the left of a wire is its
index, and the number at its right is the bit of the output index that the wire carries, in reversed
order. (a)--(c) The QFT wiring: the circuit
at \(\grvect{\theta}_0\), its phases trained, and its gates freed, where a lone \(\vect{G}\) is any
\(\mathrm{U}(2)\) and a joined pair any \(\mathrm{U}(4)\). (d) The dense reference, dashed.
(e)--(h) The DCT-IV wiring: (e) one radix-2 level, (f) the recursion unrolled, (g) its angles
free, and (h) its gates freed; it contains (c) and starts from (a). A member of any class, or the
reference, fills the blocks of \cref{fig:models}.}
\label{fig:family}
\end{figure*}
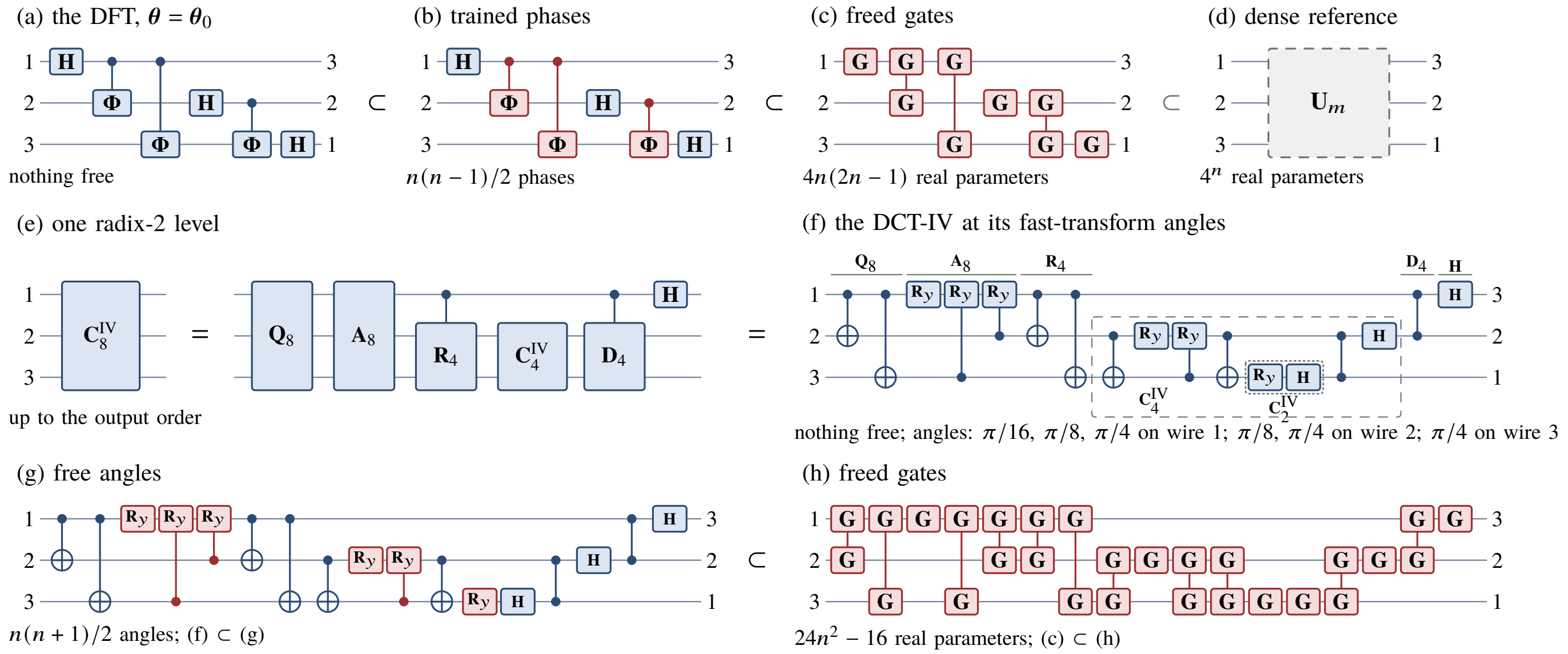

The hidden error is measured in \cref{sec:learningproblem} against the fluctuation of the tensor
about its mean along the last mode, which is assumed to be time-like. The tensor is therefore
split as
\begin{equation}
  \tY=\tYm+\tF,\qquad
  \tYm(\vect{i}):=\frac{1}{N_M}\sum_{j=1}^{N_M}\tY(i_1,\ldots,i_{M-1},j),
  \label{eq:split}
\end{equation}
where \(\tYm\) repeats the mean of each mode-\(M\) fiber, and the centered tensor \(\tF\), the
fluctuation, has mode-\(M\) fibers that sum to zero, so that the two terms are orthogonal. For a
functional MRI scan, \(M=4\) and a subscript \(x,y,z,t\) stands for \(m=1,2,3,4\). A mode-4 fiber
is then a voxel's time course, \(\tYm\) repeats the mean image at every frame, and \(\tF\) is what
resting-state analysis uses.

\subsection{The Learning Problem}
\label{sec:learningproblem}
The data place no constraint on the hidden entries, so a model of \(\tY\) and a solver are
required. Here the model is carried by a transform, which is learned once and reused, and this
turns completion into a learning problem. Let \(\symcal{T}\) be a class of unitary transforms, and
\(\Uop\in\symcal{T}\) one member. For a tensor \(\tY\) and a mask \(\Om\), let
\(\hat{\tX}(\Uop;\tY,\Om)\) be the completion that the solver returns from \(P_\Om(\tY)\), \(\Om\), and
\(\Uop\).

Tensors are drawn from a population, and \(S\) training tensors of it are given, all fully
observed. A transform is sought that minimizes the expected squared relative error on a new tensor
\(\tY\) of that population, where the expectation is over \(\tY\) and its random mask \(\Om\):
\begin{equation}
  \min_{\Uop\in\symcal{T}}\ \expect_{\tY,\Om}\,e_F^2\bigl(\hat{\tX}(\Uop;\tY,\Om)\bigr),
  \quad
  e_F(\hat{\tX}):=\frac{\varepsilon(\hat{\tX})}{\norm{P_{\Om^c}(\tF)}}.
  \label{eq:learning}
\end{equation}
The ratio is scale-free, with \(e_F=0\) for a perfect completion and \(e_F=1\) for the completion
\(P_\Om(\tY)+P_{\Om^c}(\tYm)\) with the true mean, by \eqref{eq:split}. In training,
the average over the \(S\) training tensors replaces the expectation over \(\tY\). A tensor from
another population is not covered by \eqref{eq:learning}, and the experiments test the transfer to
such tensors.

Problem \eqref{eq:learning} leaves two questions open. The first is the design of the class
\(\symcal{T}\), which is the question of \cref{sec:intro} and is addressed in
\cref{sec:transforms}. The second is the optimization over \(\symcal{T}\), which is a
problem in its own right because the objective in \eqref{eq:learning} depends on \(\Uop\) through
every step of the solver~(\cref{sec:model}), and it is the subject of
\cref{sec:learning}.
\section{Transforms}
\label{sec:transforms}

The transforms of this paper act on a tensor one mode at a time~(\cref{sec:tensor}), and the
transform of each mode is a circuit. This section builds the two circuits used here, the QFT
circuit of~\cite{an2026inpainting} and the DCT-IV circuit of~\cite{an2026compression}, at the level
the rest of the paper needs. For each circuit, it gives the arrangement of the gates, their
parameters, and the fixed transform that the circuit equals at one choice of these parameters.
Throughout this section, each circuit is an \(N\times N\) matrix with \(N=2^n\).

\subsection{Wires, Gates, and Wiring}
\label{sec:circuit}
The circuits of this paper follow the convention of quantum circuits~\cite{nielsen2010quantum}, in
which a circuit is drawn on horizontal \emph{wires}, one per qubit, and read from left to right, as
in \cref{fig:family}. A box on one wire, or a joined pair of symbols on two wires, is a
\emph{gate}. Here wire \(i\) carries bit \(a_i\) of an index \(a\in\{0,\ldots,N-1\}\), which is
counted from zero in this section and written in binary with its most significant bit first,
\(a=\sum_{i=1}^{n}a_i2^{n-i}\), so that a vector of length \(N\) is a tensor of order \(n\) with one
index of size 2 per wire. A gate is a \(2\times2\) or \(4\times4\) unitary matrix, that is, an
element of the unitary group \(\mathrm{U}(2)\) or \(\mathrm{U}(4)\), and it acts on one or two wires
and as the identity on the others. With \(\vect{I}_k\) the identity matrix of size \(k\), a one-wire gate
\(\vect{G}\) on wire \(i\) is the matrix \(\vect{G}_i=\vect{I}_{2^{i-1}}\otimes \vect{G}\otimes \vect{I}_{2^{n-i}}\), and a two-wire
gate on wires \(i\) and \(j\) is written \(\vect{G}_{ij}\). A circuit is an ordered product of gates, hence
an \(N\times N\) unitary, and the rightmost factor of the product is the leftmost gate of the
drawing. Its \emph{wiring} is the ordered list of its \emph{slots}, where a slot is the one or two
wires that a gate acts on. The wiring is fixed by the recursion of a fast transform, and the circuit
equals that transform, up to the order of its rows, when the gates hold its constants.

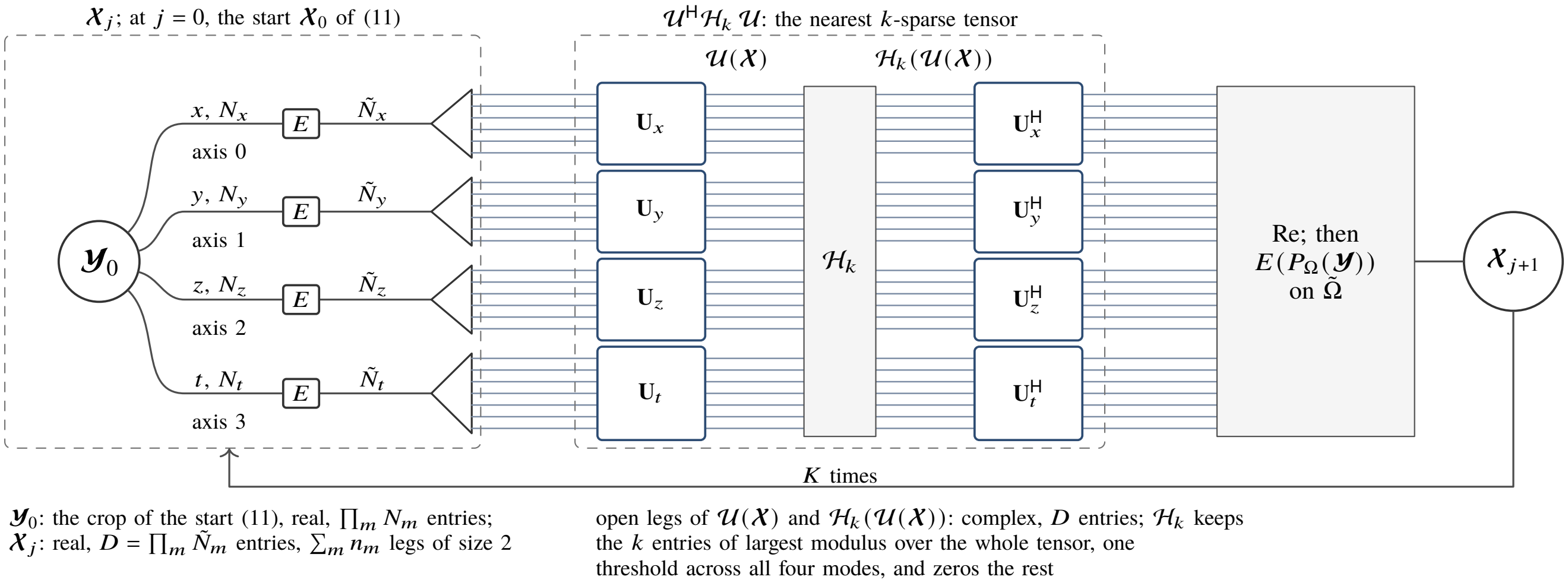
\begin{figure*}[!t]
\centering
\begin{tikzpicture}[x=1mm,y=1mm,line cap=round,line join=round,
  dim/.style={font=\scriptsize,inner sep=0.8pt},
  tag/.style={font=\tiny,inner sep=0.6pt},
  wire/.style={draw=wirecol,line width=0.45pt},
  leg/.style={draw=black!70,line width=0.6pt},
  ten/.style={draw=black!80,line width=0.7pt,fill=white},
  dense/.style={draw=fixedline,line width=0.7pt,fill=white,rounded corners=1.5pt},
  op/.style={draw=black!70,fill=black!4,inner sep=1pt,font=\footnotesize,align=center},
  est/.style={circle,draw=black!80,line width=0.7pt,fill=white,minimum size=11mm,inner sep=0pt,font=\footnotesize}]
\pgfmathsetmacro{\ws}{1.3}
\pgfmathsetmacro{\gp}{2.0}
\pgfmathtruncatemacro{\nq}{\SpaceQubits}
\pgfmathtruncatemacro{\nt}{\ColQubits}
\pgfmathsetmacro{\ybot}{-(3*\nq+\nt-1)*\ws-3*\gp}
\pgfmathsetmacro{\ymid}{\ybot/2}
\pgfmathsetmacro{\xs}{47}
\pgfmathsetmacro{\xu}{67}
\pgfmathsetmacro{\xh}{88}
\pgfmathsetmacro{\xv}{109}
\pgfmathsetmacro{\xr}{141}
\pgfmathsetmacro{\xn}{163}
\pgfmathsetmacro{\yt}{6.6}
\pgfmathsetmacro{\yl}{\ybot-6.5}
\pgfmathsetmacro{\yn}{\yl-2}
\node[circle,ten,minimum size=9mm,inner sep=0pt] (Y) at (5.5,\ymid) {$\tY_0$};
\foreach \m/\w/\f/\ang [count=\g from 0] in
    {x/\nq/0/45, y/\nq/\nq/15, z/\nq/2*\nq/-15, t/\nt/3*\nq/-45} {
  \pgfmathsetmacro{\ytop}{-(\f)*\ws-\g*\gp}
  \pgfmathsetmacro{\ylow}{\ytop-(\w-1)*\ws}
  \pgfmathsetmacro{\yc}{(\ytop+\ylow)/2}
  \draw[leg] (Y.\ang) to[out=\ang,in=180] (15,\yc) -- (\xs-4.5,\yc);
  \node[dim,anchor=south] at (19,\yc) {$\m$, $N_\m$};
  \node[ten,rounded corners=1pt,minimum width=4mm,minimum height=3.2mm,inner sep=0pt,font=\scriptsize] at (28,\yc) {$E$};
  \node[dim,anchor=south] at (36,\yc) {$\tilde N_\m$};
  \path[ten,line width=0.6pt] (\xs-4.5,\yc) -- (\xs,\ytop+0.55) -- (\xs,\ylow-0.55) -- cycle;
  \foreach \i in {1,...,\w} {
    \pgfmathsetmacro{\yy}{\ytop-(\i-1)*\ws}
    \draw[wire] (\xs,\yy) -- (\xr-11,\yy);
  }
  \node[dense,minimum width=12mm,minimum height={(\w-1)*\ws*1mm+2.6mm},inner sep=0pt,
        font=\scriptsize] at (\xu,\yc) {$\mU_\m$};
  \node[dense,minimum width=12mm,minimum height={(\w-1)*\ws*1mm+2.6mm},inner sep=0pt,
        font=\scriptsize] at (\xv,\yc) {$\mU_\m^{\hermconj}$};
  \node[dim,anchor=north west] at (15.5,\yc-1.9) {axis \g};
}
\node[op,minimum width=8mm,minimum height={(-\ybot+1.8)*1mm}] (hk) at (\xh,\ymid) {$\Hard_k$};
\node[op,minimum width=22mm,minimum height={(-\ybot+1.8)*1mm}] (pr) at (\xr,\ymid) {$\re$; then\\$E(P_\Om(\tY))$\\on $\tilde\Om$};
\node[est] (x1) at (\xn,\ymid) {$\tX_{j+1}$};
\draw[leg] (pr.east) -- (x1.west);
\node[dim,anchor=south] at (\xh-11.5,2.3) {$\Uop(\tX)$};
\node[dim,anchor=south] at (\xh+10.5,2.3) {$\Hard_k(\Uop(\tX))$};
\draw[black!55,dashed,line width=0.4pt,rounded corners=2pt] (\xu-8.5,\yt) rectangle (\xv+8.5,\ybot-2.2);
\node[dim,anchor=south] at ({(\xu+\xv)/2},\yt+0.1) {$\Uop^{\hermconj}\Hard_k\,\Uop$: the nearest $k$-sparse tensor};
\draw[black!55,dashed,line width=0.4pt,rounded corners=2pt] (-5,\yt) rectangle (\xs+1,\ybot-2.2);
\node[dim,anchor=south] at ({(\xs-4)/2},\yt+0.1) {$\tX_j$; at $j=0$, the start $\tX_0$ of \eqref{eq:start}};
\draw[leg,->] (x1.south) |- (20,\yl) -- (20,\ybot-2.2);
\node[dim,anchor=south] at ({(\xu+\xv)/2},\yl+0.1) {$K$ times};
\node[dim,anchor=north west,align=left] at (-5,\yn) {$\tY_0$: the crop of the start \eqref{eq:start}, real, $\prod_mN_m$ entries;\\
  $\tX_j$: real, $D=\prod_m\tilde N_m$ entries, $\sum_mn_m$ legs of size 2};
\node[dim,anchor=north west,align=left] at (\xu-6.5,\yn) {open legs of $\Uop(\tX)$ and $\Hard_k(\Uop(\tX))$: complex, $D$ entries; $\Hard_k$ keeps\\
  the $k$ entries of largest modulus over the whole tensor, one\\ threshold across all four modes, and zeros the rest};
\end{tikzpicture}
\caption{The model and one step of its solver \eqref{eq:step} at \(M=4\), in ITensor
notation~\cite{fishman2022itensor}. The zero-padded voxel-mean completion \(\tX_0\) of \eqref{eq:start} is
transformed by one unitary per mode, hard-thresholded, transformed back, and restored on the
observations; each block can be any transform of \cref{fig:family}. Beside each mode is its axis in
the array of the scan, counted from zero.}
\label{fig:models}
\end{figure*}

\subsection{The QFT Circuit}
\label{sec:qft}
The QFT circuit is constructed from the algebra of a fast algorithm, the radix-2
FFT~\cite{cooley1965fft,puschel2008asp}. Let \(\omega=e^{2\pi\mathrm{i}/N}\) and
\([\mF_N]_{ab}=N^{-1/2}\omega^{ab}\), the unitary DFT in the sign convention of the QFT. The
conjugate root would change the sign of every phase below and nothing else. With \(\vect{H}\) the
Hadamard gate~\cite{nielsen2010quantum} and \(\vect{W}=\diag(1,\omega,\ldots,\omega^{N/2-1})\), one
step of the FFT factors the DFT as
\begin{equation}
  \mF_N=\vect{P}_N\,(\vect{I}_2\otimes\mF_{N/2})\,(\vect{I}_{N/2}\oplus\vect{W})\,(\vect{H}\otimes\vect{I}_{N/2}),
  \label{eq:fft}
\end{equation}
where \(\oplus\) is the direct sum. Read from right to left, the first factor of \eqref{eq:fft} is
the Hadamard \(\vect{H}_1\) on wire 1, the second is a product of \(n-1\) controlled phases between
wire 1 and wires \(2,\ldots,n\), and the third is the same step on the remaining wires, whereas the
permutation \(\vect{P}_N\) only reorders the output. A controlled phase is the gate
\(\grvect{\Phi}(\theta)=\diag(1,1,1,e^{\mathrm{i}\theta})\).

With these gates, one step of the FFT can be drawn as a quantum circuit, in which the Hadamard and
the controlled phases of wire 1 are followed by the DFT of size \(N/2\) on the remaining wires.
Decomposing \(\mF_{N/2}\) in the same way, down to \(\mF_2=\vect{H}\) on wire \(n\), and omitting
the permutations gives the circuit of \cref{fig:family}(a). Leaving every angle of this circuit free
gives the QFT circuit of~\cite{an2026inpainting},
\begin{equation}
  \mU(\grvect{\theta})=\prod\nolimits_{i=n}^{1}\Bigl(\prod\nolimits_{j=i+1}^{n}\grvect{\Phi}_{ij}(\theta_{ij})\Bigr)
  \bigl(\vect{I}_{2^{i-1}}\otimes\vect{H}\otimes\vect{I}_{2^{n-i}}\bigr),
  \label{eq:qft}
\end{equation}
where the controlled phases \(\grvect{\Phi}_{ij}\) on wires \(i\) and \(j\) commute, and the factor
of \(i=1\) stands rightmost, so that the Hadamard on wire 1 acts first. The wiring has \(n\)
one-wire slots and \(n(n-1)/2\) two-wire slots. The Hadamards are fixed, and the parameters are the
angles \(\grvect{\theta}=(\theta_{ij})\), one per two-wire slot. At the angles of the FFT,
\([\grvect{\theta}_0]_{ij}=\pi/2^{j-i}\), the circuit is the DFT with its rows in bit-reversed order, since
the omitted permutations compose to the bit reversal.

\subsection{The DCT-IV Circuit}
\label{sec:dct4}
The same construction applies to a real transform, the DCT-IV, whose radix-2
recursion~\cite{puschel2008asp} is taken in the form of~\cite{an2026compression}. The DCT-IV matrix,
\([\vect{C}_N^{\mathrm{IV}}]_{ab}=\sqrt{2/N}\cos[\pi(2a+1)(2b+1)/(4N)]\), is real, symmetric and
orthogonal, and one step of its recursion factors it as
\begin{equation}
  \begin{aligned}
  \vect{C}_N^{\mathrm{IV}}={}&\vect{P}_N(\vect{H}\otimes\vect{I}_{N/2})(\vect{I}_{N/2}\oplus\vect{D})(\vect{I}_2\otimes\vect{C}_{N/2}^{\mathrm{IV}})\\
  &\qquad(\vect{I}_{N/2}\oplus\vect{R})\vect{A}_N\vect{Q}_N,
  \end{aligned}
  \label{eq:dct4factor}
\end{equation}
with the \(\vect{P}_N\) and \(\vect{H}\) of \eqref{eq:fft}. Here \(\vect{R}\) is the reversal matrix
of size \(N/2\), which reverses the order of the entries of a vector, so that
\(\vect{Q}_N=\vect{I}_{N/2}\oplus\vect{R}\) reverses the second half of a vector of length \(N\).
The matrix
\(\vect{A}_N=\bigl(\begin{smallmatrix}\cos\grvect{\Delta}&-\sin\grvect{\Delta}\\\sin\grvect{\Delta}&\cos\grvect{\Delta}\end{smallmatrix}\bigr)\),
with \(\grvect{\Delta}=\diag(\delta_b)\) and \(\delta_b=(2b+1)\pi/(4N)\), rotates the pair of
entries \(b\) and \(b+N/2\) by the angle \(\delta_b\), for \(b=0,\ldots,N/2-1\). The diagonal matrix
\(\vect{D}=\diag((-1)^c)\), for \(c=0,\ldots,N/2-1\), changes the sign of every second entry. A more
detailed derivation is presented in Section~S-I of the supplementary material.

Read from right to left, each factor of \eqref{eq:dct4factor} is a product of gates on wire 1 and
the wires below it, so that one step of the recursion is the quantum circuit of
\cref{fig:family}(e). The two reversals are \(n-1\) controlled NOT gates~\cite{nielsen2010quantum}
each, \(\vect{A}_N\) is one rotation of wire 1 and \(n-1\) controlled rotations,
\(\vect{I}_{N/2}\oplus\vect{D}\) is one controlled sign, and \(\vect{H}\otimes\vect{I}_{N/2}\) is one
Hadamard. Decomposing \(\vect{C}_{N/2}^{\mathrm{IV}}\) in the same way and omitting the permutations
gives the circuit of \cref{fig:family}(f), which is \(\vect{C}_N^{\mathrm{IV}}\) with its rows in
bit-reversed order. Its parameters are the angles of its rotations, one per rotation, and at any
angles the circuit is real and orthogonal. The circuit has \(\tfrac32n(n+1)-1\) gates, of which
\(n(n+1)/2\) are rotations.
\section{Model and Solver}
\label{sec:model}
This section gives the model and the solver that the learning problem left open, for one fixed
transform \(\Uop\in\symcal{T}\). The model is that the tensor is nearly sparse under \(\Uop\), and
the solver is iterative hard thresholding, whose output is the completion \(\hat{\tX}(\Uop;\tY,\Om)\)
of \eqref{eq:learning}.

\subsection{The Padding and the Transform}
\label{sec:tensor}
The transform does not act on the tensor \(\tY\) itself but on a zero-padded copy of it, because
the QFT and DCT-IV circuits need a size that is a power of two. The tensor \(\tY\) and its sizes
are called native. The padding \(E\) appends zeros to mode \(m\) up to the size
\(\tilde N_m=2^{n_m}\ge N_m\), and \(E^\top\) crops them off again, so that \(E^\top E\) is the
identity. A padded tensor has \(D:=\prod_m\tilde N_m\) entries, and a tilde marks a padded size. From here
on an undecorated \(\tX\) is a padded tensor, whereas the completion
\(\hat{\tX}\) is native. The padded entries, with multi-indices
\(\Pi=\Set{\vect{i}\given i_m>N_m\text{ for some }m}\), are not data and are never scored. Those of
a subset \(\Pi_0\subseteq\Pi\) are held at zero and count as observed, so that the padded
observed set is \(\tilde\Om=\Om\cup\Pi_0\), and the others are left free for the solver to fill. Only
entries padded along the last mode alone may be free, so that each lies on a native fiber, and the
experiments state which are.

The transform acts on a padded tensor one mode at a time. The mode-\(m\) unfolding \([\tX]_{(m)}\) is
the matrix whose columns are the mode-\(m\) fibers of \(\tX\), with the index of mode \(m\) on the
rows and the other indices on the columns in row-major order. A matrix \(\vect{A}\) with
\(\tilde N_m\) columns acts on mode \(m\) through the mode-\(m\) product \(\tX\times_m\vect{A}\),
which multiplies every mode-\(m\) fiber by \(\vect{A}\), so that
\([\tX\times_m\vect{A}]_{(m)}:=\vect{A}[\tX]_{(m)}\). With one unitary
\(\mU_m\in\Complex^{\tilde N_m\times\tilde N_m}\) per mode, the separable transform is
\begin{equation}
  \begin{aligned}
  \Uop(\tX)&:=\tX\times_1\mU_1\times_2\cdots\times_M\mU_M,\\
  \Vect(\Uop(\tX))&=(\mU_1\otimes\cdots\otimes\mU_M)\Vect(\tX),
  \end{aligned}
  \label{eq:kron}
\end{equation}
where \(\Vect(\cdot)\) stacks the entries of a tensor into a column in row-major order, with
\(i_M\) varying fastest. The \(D\times D\) unitary \(\mU:=\mU_1\otimes\cdots\otimes\mU_M\) is thus the
matrix of \(\Uop\), and the column-major order of~\cite{kolda2009tensor} would reverse its factors.
The class \(\symcal{T}\) of the learning problem is a set of such transforms. In \cref{fig:models},
each block is the unitary of one mode, and the \(n_m\) wires of its circuit are legs of size 2 of
the padded tensor.

\subsection{The Completion Problem and Its Solver}
\label{sec:iht}
Since the tensor is taken to be nearly sparse under the transform, the completion is sought, among the
padded tensors that agree with the data, as the one whose coefficients are the closest to sparse.
The distance to sparsity is measured by hard thresholding. For a budget \(k\in\{1,\ldots,D\}\),
the operator \(\Hard_k\) keeps the \(k\) entries of largest modulus over the whole tensor and zeros
the rest. A tensor with at most \(k\) nonzero entries is called \(k\)-sparse, and
\(\Hard_k(\Uop(\tX))\) is the \(k\)-sparse tensor nearest to the coefficients \(\Uop(\tX)\) of a
padded tensor \(\tX\). The unknown \(\tX\) is real and is not sparse itself, and the problem
minimizes what the thresholding removes from its coefficients:
\begin{equation}
  \begin{aligned}
  \min_{\tX}\ &\tfrac12\norm{\Uop(\tX)-\Hard_k(\Uop(\tX))}^2\\
  \text{s.t.}\ &P_{\tilde\Om}(\tX)=E(P_\Om(\tY)).
  \end{aligned}
  \label{eq:problem}
\end{equation}
The objective is half the energy of the coefficients outside the \(k\) largest. The constraint
holds \(\tX\) at the data on \(\Om\) and at zero on \(\Pi_0\), and a real padded tensor that
satisfies it is called feasible.

The solver of problem \eqref{eq:problem} is iterative hard thresholding
(IHT)~\cite{blumensath2009iht}, which repeats one step in two parts. The first part replaces a
tensor \(\tX\) by the nearest tensor with \(k\)-sparse coefficients, which is
\(\Uop^{\hermconj}(\Hard_k(\Uop(\tX)))\) because the transform is unitary, and which is complex
when the transform is. The second part returns to the nearest feasible tensor, which restores the
entries of \(\tilde\Om\) and takes the real part elsewhere. From a start \(\tX_0\), the two parts
give, for \(j=0,\ldots,K-1\),
\begin{equation}
  \tX_{j+1}=E(P_\Om(\tY))+P_{\tilde\Om^c}\bigl(\re\,\Uop^{\hermconj}(\Hard_k(\Uop(\tX_j)))\bigr).
  \label{eq:step}
\end{equation}
Since each part moves to a nearest point, a step never raises the objective of
\eqref{eq:problem}. For a real transform, \eqref{eq:step} is the unit-step iteration
of~\cite{blumensath2009iht} for the measurement operator \(P_{\tilde\Om}\Uop^{\hermconj}\), written
on the tensor in place of its coefficients. The step is the same for every transform, and it costs
two transforms and one selection of the \(k\) largest moduli among \(D\).

Because the problem is non-convex, the start matters, and a simple one is used. It has the form of
a step, with the mean of each fiber in place of the thresholded tensor:
\begin{equation}
  \tX_0:=E(P_\Om(\tY))+P_{\tilde\Om^c}(\tYm_\Om),
  \label{eq:start}
\end{equation}
where \(\tYm_\Om\) is the mean \(\tYm\) of \eqref{eq:split} taken over the observed entries of each
mode-\(M\) fiber alone and repeated along the padded fiber, and the mean of all observed entries
stands in for a fiber that has none. The start is feasible, and its crop \(\tY_0:=E^\top(\tX_0)\)
is a completion by itself, the voxel-mean completion on fMRI. After \(K\) steps, the completion is
\(\hat{\tX}=E^\top(\tX_K)\), which is the \(\hat{\tX}(\Uop;\tY,\Om)\) of the learning problem.
\Cref{alg:iht} is the whole method, and \cref{fig:models} draws one of its steps.

\begin{algobox}
\begin{algo}[Transform-sparse completion]\label{alg:iht}\algobody
\begin{algorithmic}[1]
\Require \(P_\Om(\tY)\), \(\Om\), \(\Pi_0\), \(\tilde\Om\), the transform \(\Uop\), the budget
  \(k\), the steps \(K\)
\Ensure the completion \(\hat{\tX}\)
\State \(\tX_0\gets\) the start of \eqref{eq:start}
\For{\(j=0,\ldots,K-1\)}
  \State \(\tX_{j+1}\gets E(P_\Om(\tY))+P_{\tilde\Om^c}\bigl(\re\,\Uop^{\hermconj}(\Hard_k(\Uop(\tX_j)))\bigr)\)
\EndFor
\State \Return \(\hat{\tX}\gets E^\top(\tX_K)\)
\end{algorithmic}
\end{algo}
\end{algobox}

\subsection{Assumptions}
\label{sec:sparse}
Two assumptions describe the setting in which the method is designed and tested, one on the tensor
and one on the sampling. Since the problem is posed on padded tensors, the true tensor enters as an
extension of \(\tY\), that is, a padded tensor \(\tX^\star\) that equals \(\tY\) on the native
entries and zero on the held ones. An extension is feasible, and it is \(E(\tY)\) when no padded
entry is free.

\begin{assumption}[Sparsity]\label{ass:sparsity}
For a small \(\eta>0\), there is an extension \(\tX^\star\) of \(\tY\) with
\(\norm{\Uop(\tX^\star)-\Hard_k(\Uop(\tX^\star))}\le\eta\norm{\tF}\).
\end{assumption}

\begin{assumption}[Missing at random]\label{ass:mar}
The mask \(\Om\) is independent of \(\tY\), and each entry is observed independently with
probability \(s\).
\end{assumption}

\Cref{ass:sparsity} says that the objective of \eqref{eq:problem} is small at an extension, on the
scale of the fluctuation \(\tF\), which is the scale that \(e_F\) measures, and the experiments
measure how far it holds. \Cref{ass:mar} models scattered entries, and masks that drop whole slices
of a tensor are outside it.
\section{Learning the Transform}
\label{sec:learning}
The learning problem \eqref{eq:learning} left open how the transform is optimized over its class
\(\symcal{T}\). The problem is replaced here by a surrogate of the same form that runs no solver,
and the gates of the circuits are then trained on it by alternating minimization or by Adam.

\subsection{The Objective}
\label{sec:surrogate}
The learning problem \eqref{eq:learning} minimizes over \(\symcal{T}\) the expectation of the
squared relative error \(e_F^2\) of the completion. In training, the average over the \(S\) training
tensors replaces the expectation over the tensor, but the error of the completion remains, and fitting it
requires a mask drawn for every training tensor and a gradient through all \(K\) steps of
\cref{alg:iht}, as in~\cite{an2026inpainting}, which is too costly at the size of a scan. The
surrogate therefore keeps the form of \eqref{eq:learning} and replaces the relative error of the
completion by a relative distance that needs neither a mask nor the solver, which is the distance from
the coefficients of a training tensor to the nearest \(k\)-sparse tensor:
\begin{equation}
  \min_{\Uop\in\symcal{T}}J(\Uop):=\frac{1}{S|\symcal{K}|}\sum_{i=1}^{S}\sum_{k\in\symcal{K}}\!
  \frac{\norm{\Uop(\tX_i)-\Hard_k(\Uop(\tX_i))}^2}{\norm{\tX_i}^2}.
  \label{eq:objective}
\end{equation}
The data of \eqref{eq:objective} are the \(S\) training tensors, and no mask is drawn. Training
tensor \(i\) enters through \(\tX_i:=E(\tF_i)\in\Real^{\tilde N_1\times\cdots\times\tilde N_M}\),
which is its fluctuation \(\tF_i\) of \eqref{eq:split} padded with zeros, so that \(\Uop\) and
\(\Hard_k\) act on a padded tensor, as they do in the solver. The only variable is the transform
\(\Uop\), and the budget \(k\) runs over the set \(\symcal{K}\), which holds four budgets given in
the supplementary material.

As \(e_F\) is, each term of \(J\) is a ratio to the norm of the fluctuation, since
\(\norm{\tX_i}=\norm{\tF_i}\), so that it is scale-free, and the mean is left out of the fit
because the start of the solver already supplies it. Each term is the share of the energy of
\(\tX_i\) outside its \(k\) largest coefficients, which is, up to a factor, the objective of the
completion problem \eqref{eq:problem} at \(\tX_i\). The mean over \(\symcal{K}\) stands where the
solver has a single budget, chosen for each mask. Since \(J\) contains neither the mask nor the
solver of \eqref{eq:learning}, a lower \(J\) does not by itself give a lower \(e_F\).

\subsection{Training the Gates}
\label{sec:procrustes}
\begin{table}[!t]
\caption{The parametrized gates, each with its diagram, its free parameters and its matrix, and
the trained classes, each with its number of real parameters on mode \(m\) and its rotation step. A dot marks
the control wire of a two-wire gate, and \(\ell\) runs over the trained gates of mode \(m\).}
\label{tab:gates}
\centering\footnotesize
\tikzset{gt/.style={draw=trainline,line width=0.6pt,fill=trainfill,rounded corners=1pt,
  minimum width=4.4mm,minimum height=3mm,inner sep=0pt,font=\scriptsize}}
\newcommand{\gateone}[1]{\tikz[x=1mm,y=1mm,baseline=-0.6ex]{
  \draw[wirecol,line width=0.45pt] (0,0) -- (10,0);
  \node[gt] at (5,0) {#1};}}
\newcommand{\gatectl}[1]{\tikz[x=1mm,y=1mm,baseline=-0.6ex]{
  \draw[wirecol,line width=0.45pt] (0,2.4) -- (10,2.4) (0,-2.4) -- (10,-2.4);
  \draw[trainline,line width=0.6pt] (5,2.4) -- (5,-2.4);
  \fill[trainline] (5,2.4) circle (0.55);
  \node[gt] at (5,-2.4) {#1};}}
\newcommand{\gatetwo}[1]{\tikz[x=1mm,y=1mm,baseline=-0.6ex]{
  \draw[wirecol,line width=0.45pt] (0,2.4) -- (10,2.4) (0,-2.4) -- (10,-2.4);
  \draw[trainline,line width=0.6pt] (5,2.4) -- (5,-2.4);
  \node[gt] at (5,2.4) {#1};
  \node[gt] at (5,-2.4) {#1};}}
\setlength{\tabcolsep}{2pt}
\begin{tabular*}{\linewidth}{@{}l@{\extracolsep{\fill}}ll@{}}
\toprule
diagram & free parameters & matrix \\
\midrule
\addlinespace[3pt]
\gatectl{$\grvect{\Phi}$} & one angle \(\theta\) &
  \(\grvect{\Phi}(\theta)=\diag(1,1,1,e^{\mathrm{i}\theta})\) \\
\addlinespace[5pt]
\gateone{$\vect{R}_y$} & one angle \(\theta\) &
  \(\vect{R}_y(\theta)=\bigl(\begin{smallmatrix}\cos(\theta/2)&-\sin(\theta/2)\\
  \sin(\theta/2)&\cos(\theta/2)\end{smallmatrix}\bigr)\) \\
\addlinespace[5pt]
\gatectl{$\vect{R}_y$} & one angle \(\theta\) & \(\vect{I}_2\oplus\vect{R}_y(\theta)\) \\
\addlinespace[5pt]
\gateone{$\vect{G}$} & the gate, 4 real numbers & any \(\vect{G}\in\mathrm{U}(2)\) \\
\addlinespace[5pt]
\gatetwo{$\vect{G}$} & the gate, 16 real numbers & any \(\vect{G}\in\mathrm{U}(4)\) \\
\addlinespace[3pt]
\midrule
class & real parameters & rotation step of mode \(m\) \\
\midrule
(b) phases & $n_m(n_m-1)/2$ & $\vect{G}_\ell\gets\grvect{\Phi}(\arg[\vect{M}_{m,\ell}]_{44})$ \\
(c) freed gates & $4n_m(2n_m-1)$ & $\vect{G}_\ell\gets$ polar factor of $\vect{M}_{m,\ell}$ \\
(h) freed gates & $24n_m^2-16$ & as (c), on the DCT-IV wiring \\
(d) reference & $4^{n_m}$ & \(\mU_m\gets\) polar factor of \(\vect{M}_m\) \\
\bottomrule
\end{tabular*}
\end{table}
The parameters of a class are those of its gates, and \cref{tab:gates} lists the parametrized
gates and the trained classes. Let \(\grvect{\theta}_m\) collect the free parameters of mode \(m\),
so that the matrix of the mode is
\(\mU_m(\grvect{\theta}_m)\in\Complex^{\tilde N_m\times\tilde N_m}\), and let
\(\grvect{\theta}=(\grvect{\theta}_1,\ldots,\grvect{\theta}_M)\). On a padded tensor
\(\tX\in\Real^{\tilde N_1\times\cdots\times\tilde N_M}\), which every \(\tX_i\) of
\eqref{eq:objective} is, the separable transform is then
\begin{equation}
  \Uop_{\grvect{\theta}}(\tX):=\tX\times_1\mU_1(\grvect{\theta}_1)\times_2\cdots
  \times_M\mU_M(\grvect{\theta}_M),
  \label{eq:param}
\end{equation}
and problem \eqref{eq:objective} is the minimization of \(J(\Uop_{\grvect{\theta}})\) over
\(\grvect{\theta}\). A training runs \(R\) rounds from the QFT circuit, and
\(\grvect{\theta}^{(r)}\) denotes the parameters after round \(r=1,\ldots,R\), with
\(\grvect{\theta}^{(0)}=\grvect{\theta}_0\). The two optimizers differ in the round that takes
\(\grvect{\theta}^{(r-1)}\) to \(\grvect{\theta}^{(r)}\).

Alternating minimization~\cite{sezer2011separable,ravishankar2015l0} takes the thresholding and the
gates in turn, which needs no gradient and no step size, and its round is called a sweep. Sweep
\(r\) first thresholds the coefficients of every training tensor at the parameters that start it
and keeps their mean over the budgets,
\begin{equation}
  \bar{\tC}_i=\frac{1}{|\symcal{K}|}\sum_{k\in\symcal{K}}
    \Hard_k\bigl(\Uop_{\grvect{\theta}^{(r-1)}}(\tX_i)\bigr),
  \label{eq:code}
\end{equation}
which costs one transform per tensor because the thresholded tensors of one tensor are nested in
\(k\). The tensor \(\bar{\tC}_i\) stays fixed for the rest of the sweep, and the gates of mode
\(m\) see it and the data only through the matrix
\begin{equation}
  \vect{M}_m:=\sum_{i=1}^{S}\frac{[\bar{\tC}_i]_{(m)}[\tZ_i]_{(m)}^{\hermconj}}{\norm{\tX_i}^2}
  \in\Complex^{\tilde N_m\times\tilde N_m},
  \label{eq:modemat}
\end{equation}
where \(\tZ_i:=\tX_i\times_{m'\ne m}\mU_{m'}\) is \(\tX_i\) transformed on every mode but \(m\), with
the other modes at their latest parameters. The environment~\cite{evenbly2009algorithms} of a
trained gate \(\vect{G}_\ell\) of mode \(m\) is the \(2\times2\) or \(4\times4\) matrix
\(\vect{M}_{m,\ell}\) obtained by contracting \(\vect{M}_m\) with the other gates of the mode, so
that \(\re\Tr(\vect{M}_m^{\hermconj}\mU_m)=\re\Tr(\vect{M}_{m,\ell}^{\hermconj}\vect{G}_\ell)\). The
sweep then moves the trained gates of each mode in turn, each to its exact minimizer with the
other gates at their latest values,
\begin{equation}
  \begin{aligned}
  \vect{G}_\ell^{(r)}&=\Argmin_{\vect{G}_\ell}\sum_{i=1}^{S}
    \frac{\norm{\Uop_{\grvect{\theta}}(\tX_i)-\bar{\tC}_i}^2}{\norm{\tX_i}^2}\\
  &=\Argmax_{\vect{G}_\ell}
    \re\Tr\bigl(\vect{M}_{m,\ell}^{\hermconj}\vect{G}_\ell\bigr),
  \end{aligned}
  \label{eq:als}
\end{equation}
where \(\vect{G}_\ell^{(r)}\) is gate \(\ell\) of \(\grvect{\theta}^{(r)}\), and the sum is \(J\),
up to a factor and a constant, with every \(\Hard_k(\Uop_{\grvect{\theta}}(\tX_i))\) held at its
value in \eqref{eq:code}. The
maximizer is in closed form, which is the rotation step of \cref{tab:gates}. A freed gate takes the
polar factor of its environment, as in the two-dimensional Procrustes steps of~\cite{rusu2017fast}, a
controlled phase takes its angle from one entry of the environment, and the reference, whose only
gate is \(\mU_m\) with the environment \(\vect{M}_m\), takes the solution of the orthogonal
Procrustes problem~\cite{schonemann1966procrustes}. The gates of a mode are updated in order, and
the pass is repeated until the gain is small, on \(\tilde N_m\times\tilde N_m\) matrices alone,
whatever \(D\) and \(S\), because \(\vect{M}_m\) does not depend on \(\mU_m\). \Cref{alg:training}
is the whole training.

The phases of class~(b) can also be trained by Adam~\cite{kingma2015adam}, whose round is one
step on the gradient of \(J(\Uop_{\grvect{\theta}})\) at \(\grvect{\theta}^{(r-1)}\). The gradient
is taken with the support of each \(\Hard_k\) held fixed, and it is computed on the term of one
training tensor, drawn at random at each step. The step needs no constraint, because
\(\grvect{\Phi}(\theta)\) is unitary for every real angle \(\theta\), so that the circuit stays
unitary after every step. Whatever the optimizer, a lower \(J\) does not by itself give a lower
\(e_F\), and the transform that is kept is therefore selected by \(e_F\). Along the training, the
transform is scored by the \(e_F\) of \cref{alg:iht}, run for a few steps on validation tensors,
and the sweep or the Adam step with the lowest validation error is kept, which need not be the
last.

\begin{algobox}
\begin{algo}[Transform learning]\label{alg:training}\algobody
\begin{algorithmic}[1]
\Require the padded fluctuations $\tX_i$ of the training tensors, $i=1,\ldots,S$; the budgets
  $\symcal{K}$; the number of sweeps $R$; a start $\mU_m$, $m=1,\ldots,M$ (\(\grvect{\theta}_0\))
\Ensure the learned transform $\Uop$
\For{$r=1,\ldots,R$}
  \State $\bar{\tC}_i\gets\frac{1}{|\symcal{K}|}\sum_{k\in\symcal{K}}\Hard_k(\Uop(\tX_i))$ for
    every $i$
  \For{$m=1,\ldots,M$}
    \State $\tZ_i\gets\tX_i\times_{m'\ne m}\mU_{m'}$ for every $i$
    \State $\vect{M}_m\gets\sum_i[\bar{\tC}_i]_{(m)}[\tZ_i]_{(m)}^{\hermconj}/\norm{\tX_i}^2$
    \State update $\mU_m$ by its rotation step of \cref{tab:gates}
  \EndFor
  \State score $\Uop$ by \cref{alg:iht} on the validation tensors
\EndFor
\State \Return the $\mU_m$ of the sweep with the lowest validation error
\end{algorithmic}
\end{algo}
\end{algobox}
\section{Analysis}
\label{sec:analysis}
Since a lower \(J\) does not by itself give a lower \(e_F\), the analysis states what can be
proved instead. Its two results concern the descent of \(J\) in the training and the hidden error of a
completion. Their proofs are in the supplementary material.
The surrogate and the completion problem are built on one distance. Let
\(d_k(\tX;\Uop):=\norm{\Uop(\tX)-\Hard_k(\Uop(\tX))}\) be the distance of the coefficients of a
padded tensor from the \(k\)-sparse tensors. The objective of the completion problem
\eqref{eq:problem} is \(\tfrac12d_k(\tX;\Uop)^2\) and is minimized over the tensor, whereas \(J\) is
the mean of \(d_k(\tX_i;\Uop)^2/\norm{\tX_i}^2\) over the training tensors and the budgets, and is
minimized over the transform.

\subsection{Classes and Training}
\label{sec:analysis-training}
The classes of \cref{fig:family} used in the experiments are nested,
(a)~$\subset$~(b)~$\subset$~(c)~$\subset$~(h), and the dense reference~(d) contains them all. The
minimum of \(J\) exists on each class, and a larger class cannot have a higher one. This is the order of the minima, not of the values that a training reaches, since
\(J\) is not convex on any class. The training itself is followed through the value of \(J\)
after each sweep.

\begin{prop}[Descent]\label{prop:nesting}
Let $\grvect{\theta}^{(r)}$ be the parameters after sweep $r$ of \cref{alg:training}, with any
rotation step of \cref{tab:gates}. Then, for every $r\ge1$,
\begin{equation}
  J\bigl(\Uop_{\grvect{\theta}^{(r)}}\bigr)\le J\bigl(\Uop_{\grvect{\theta}^{(r-1)}}\bigr),
  \label{eq:descent}
\end{equation}
and $J(\Uop_{\grvect{\theta}^{(r)}})$ converges as $r\to\infty$.
\end{prop}
\Cref{prop:nesting} is block descent, as in~\cite{ravishankar2015l0}, because every step of a
sweep, the thresholding \eqref{eq:code} or a gate update \eqref{eq:als}, minimizes the same sum
exactly over one group of variables. No limit point of the parameters is claimed. Adam on the
phases lies outside the statement.

\subsection{The Hidden Error}
\label{sec:analysis-error}
The hidden error of a feasible tensor is bounded by its distance \(d_k\), by that of the true
tensor, and by a factor that the observed entries set.
\begin{thm}[Hidden error]\label{thm:bound}
Let $\Uop$ be unitary and $k$ a budget, let $\tX$ be feasible for \eqref{eq:problem}, as every
iterate of \eqref{eq:step} is, and let $\tX^\star$ be an extension of $\tY$
(\cref{sec:sparse}). Let $\rho:=d_k(\tX;\Uop)$ and $\tau:=d_k(\tX^\star;\Uop)$, let
$\tD:=\Uop^{\hermconj}\bigl(\Hard_k(\Uop(\tX))-\Hard_k(\Uop(\tX^\star))\bigr)$ be the difference of
the tensors with $k$-sparse coefficients nearest to $\tX$ and to $\tX^\star$, and let
$\alpha:=\norm{P_{\tilde\Om}(\tD)}^2/\norm{\tD}^2$ be the share of its energy on $\tilde\Om$
($\alpha:=1$ if $\tD=0$). If $\alpha>0$, then
\begin{equation}
  \norm{P_{\Om^c}\bigl(E^\top(\tX)-\tY\bigr)}\le\norm{\tX-\tX^\star}
  \le\frac{\rho+\tau}{\sqrt{\alpha}}.
  \label{eq:hidden}
\end{equation}
\end{thm}
The theorem holds for any mask. For the completion $\hat{\tX}=E^\top(\tX_K)$, the left side of
\eqref{eq:hidden} is the numerator of $e_F$ in \eqref{eq:learning}. The solver lowers $\rho$,
which never rises along its steps, and \cref{ass:sparsity} is the
statement that $\tau\le\eta\norm{\tF}$ for some extension.

The training sees the fluctuation alone, whereas $\tau$ is a distance of the whole tensor, mean
image included. The two are tied by the largest share $\kappa\in(0,1]$ of the constant that the
unitary of the last mode puts in one coefficient. Let the entries padded along the last mode
alone be free, as in the experiments, let $\tX^\star$ be the extension whose free entries hold the
mean of their fiber, and let $\bar{\tX}^\star:=\tX^\star-E(\tF)$ be its mean part. The mean image
then costs $L:=\prod_{m<M}\tilde N_m$ of the $k$ coefficients and a remainder (supplementary
material), and \eqref{eq:hidden} bounds the error of the completion at every budget $k\ge L$ by
\begin{equation}
  e_F(\hat{\tX})\le
  \frac{\rho+d_{k-L}(E(\tF);\Uop)+\sqrt{1-\kappa}\,\norm{\bar{\tX}^\star}}
  {\sqrt{\alpha}\,\norm{P_{\Om^c}(\tF)}}.
  \label{eq:link}
\end{equation}
The second term of the numerator is a distance of the fluctuation alone, and its square over
$\norm{\tF}^2$ is the term that the tensor being completed would contribute to $J$ at the budget
$k-L$. The third term vanishes at $\kappa=1$, which the QFT circuit has at any phases, whereas
the freed gates and the dense reference do not fix $\kappa$ (supplementary material).
Inequality \eqref{eq:link} is thus the link, for every class, between the learning problem
\eqref{eq:learning} and the surrogate \eqref{eq:objective}.

The training lowers the second term of \eqref{eq:link} on the training tensors. Since $d_k$
does not rise with $k$, the mean of $d_{k-L}(\tX_i;\Uop)^2/\norm{\tX_i}^2$ over these tensors is
at most $|\symcal{K}|\,J(\Uop)$ for every solver budget $k\ge k_0+L$, where $k_0$ is the smallest
budget of $\symcal{K}$, which is why $k_0$ is set to $k_1-L$, below the second budget $k_1$.
Nothing here ties the training tensors to a new subject, and \cref{sec:subjects} tests that
transfer instead. The term $\alpha$ is in neither objective, and a class that lowers $J$ may
lower $\alpha$ too. This is the sense in which a lower $J$ need not give a better completion
(\cref{sec:intro}).

The bound is a posteriori, since $\tau$ needs the truth, $\rho$ the completion, and $\alpha$ both, so
that it explains an error and does not predict one. The factor $\alpha$ cannot be dropped, since a
feasible tensor and a different extension, both with $k$-sparse coefficients, give $\rho=\tau=0$
with a nonzero error. No lower bound on $\alpha$ is claimed. Such a bound would be a restricted
isometry constant, as IHT's own guarantee assumes~\cite{blumensath2009iht}, and whether one holds
at the budgets selected in \cref{sec:results}, which are a large share of $|\Om|$, is open.
The empirical coverage of the bound is reported in \cref{sec:analysis-checks}, and the measured
\(J\) in the supplementary material.
\section{Experiments}
\label{sec:results}
The experiments answer three questions on resting-state fMRI. The first is whether training more
of a circuit, from no gate to the phases to every gate, gives a better completion on subjects that
no training saw. The second is how the trained circuits compare with low-rank models and a 3-D
U-Net, and the third is what the padding contributes and how tight the bound of \cref{thm:bound}
is.
\begin{table*}[!t]
\caption{Across subjects: $e_F$ and NRMSE (standard scale, units of
$10^{-3}$), the mean over the test scans of each dataset; lower is better, in each
column bold the lowest and underlined the second. Italic: the proposed rows, with the classes of
\cref{fig:family}. The dense unitary is the unstructured reference of \cref{sec:procrustes}, and a
trained row is fitted to the training subjects of its own dataset. For $e_F$, 1 is the true voxel
mean.}
\label{tab:subjects}
\centering\footnotesize
\setlength{\tabcolsep}{3.5pt}
\begin{tabular}{@{}l*{12}{c}@{}}
\toprule
 & \multicolumn{6}{c}{COBRE} & \multicolumn{6}{c}{ABIDE NIAK} \\
\cmidrule(lr){2-7}\cmidrule(l){8-13}
 & \multicolumn{3}{c}{$e_F$} & \multicolumn{3}{c}{NRMSE ($10^{-3}$)} & \multicolumn{3}{c}{$e_F$} & \multicolumn{3}{c}{NRMSE ($10^{-3}$)} \\
\cmidrule(lr){2-4}\cmidrule(lr){5-7}\cmidrule(lr){8-10}\cmidrule(l){11-13}
observed fraction $s$ & 10\% & 30\% & 50\% & 10\% & 30\% & 50\% & 10\% & 30\% & 50\% & 10\% & 30\% & 50\% \\
\midrule
\multicolumn{13}{@{}l}{Fitted to the scan alone} \\
\qquad voxel mean $\tY_0$ & 1.048 & 1.017 & 1.012 & 9.88 & 8.45 & 7.11 & 1.038 & 1.012 & 1.008 & 12.45 & 10.74 & 9.05 \\
\addlinespace[2pt]
\multicolumn{13}{@{}l}{\quad Low-rank models} \\
\qquad TMac~\cite{xu2015tmac} & 0.617 & 0.287 & 0.159 & 5.78 & 2.39 & 1.11 & 0.696 & 0.345 & 0.215 & 8.31 & 3.70 & 1.92 \\
\qquad MPCA~\cite{lu2008mpca} & 0.757 & 0.338 & 0.188 & 7.13 & 2.82 & 1.31 & 0.748 & 0.362 & 0.245 & 8.89 & 3.90 & 2.19 \\
\qquad RTTC~\cite{steinlechner2016rttc} & 0.756 & 0.442 & 0.330 & 7.04 & 3.64 & 2.29 & 0.788 & 0.556 & 0.441 & 9.39 & 5.90 & 3.99 \\
\qquad TT-IHT~\cite{rauhut2017tiht} & 0.783 & 0.490 & 0.337 & 7.31 & 4.03 & 2.34 & 0.813 & 0.602 & 0.443 & 9.62 & 6.40 & 4.00 \\
\qquad TNN~\cite{zhang2017tsvd} & 0.821 & 0.434 & 0.239 & 7.70 & 3.57 & 1.66 & 0.880 & 0.521 & 0.304 & 10.51 & 5.51 & 2.72 \\
\qquad ATNN~\cite{peng2025atnn} & 0.746 & 0.466 & 0.326 & 6.96 & 3.82 & 2.26 & 0.790 & 0.550 & 0.410 & 9.41 & 5.84 & 3.69 \\
\addlinespace[2pt]
\multicolumn{13}{@{}l}{\quad \cref{alg:iht} under a fixed transform} \\
\qquad \textit{padded DCT-II} & 0.630 & 0.246 & 0.111 & 5.89 & 2.02 & 0.77 & 0.722 & 0.339 & 0.167 & 8.63 & 3.60 & 1.50 \\
\qquad \textit{(a) circuit at $\grvect{\theta}_0$} & 0.587 & 0.237 & 0.121 & 5.49 & 1.95 & 0.84 & 0.678 & 0.301 & 0.157 & 8.08 & 3.19 & 1.40 \\
\addlinespace[3pt]
\multicolumn{13}{@{}l}{Trained on the training subjects} \\
\multicolumn{13}{@{}l}{\quad Deep network} \\
\qquad 3-D U-Net & 0.584 & 0.297 & 0.231 & 5.48 & 2.45 & 1.61 & \textbf{0.614} & 0.313 & 0.239 & \textbf{7.30} & 3.30 & 2.13 \\
\addlinespace[2pt]
\multicolumn{13}{@{}l}{\quad \cref{alg:iht} under a trained transform} \\
\qquad \textit{(b) phases trained} & 0.568 & 0.228 & 0.118 & 5.31 & 1.87 & 0.82 & 0.667 & 0.295 & 0.154 & 7.98 & 3.13 & 1.38 \\
\qquad \textit{(c) gates freed} & \underline{0.544} & 0.223 & 0.113 & \underline{5.08} & 1.83 & 0.78 & 0.652 & \underline{0.289} & \underline{0.152} & 7.80 & \underline{3.06} & \underline{1.36} \\
\qquad \textit{(h) DCT-IV gates freed} & \textbf{0.531} & \textbf{0.208} & \underline{0.100} & \textbf{4.95} & \textbf{1.70} & \underline{0.69} & \underline{0.642} & \textbf{0.280} & \textbf{0.145} & \underline{7.67} & \textbf{2.95} & \textbf{1.29} \\
\addlinespace[2pt]
\qquad dense unitary (reference) & 0.626 & \underline{0.212} & \textbf{0.094} & 5.85 & \underline{1.74} & \textbf{0.65} & 0.678 & 0.301 & 0.157 & 8.08 & 3.19 & 1.40 \\
\bottomrule
\end{tabular}
\end{table*}

\subsection{Setup}
\label{sec:protocol}
Every method is scored on the same masks and start, at a grid point chosen without the hidden
entries. The details are in the supplementary material.

\subsubsection{Data}
Two datasets of resting-state fMRI are used, COBRE~\cite{bellec2015cobre} and ABIDE NIAK, the NIAK
version of ABIDE~\cite{dimartino2014abide,craddock2013pcp}. Both are spatially smoothed by their
release, and each is taken as one population of \cref{sec:problem}. A scan is a tensor \(\tY\) of
order \(M=4\), with \((N_x,N_y,N_z)=(\DimX,\DimY,\DimZ)\) voxels and \(N_t\) frames, and a subject
gives one scan.

The subjects of a dataset are split into three sets that share no subject. The \(S=\TrainN\)
training subjects give the fully observed training tensors, each the first 128 frames of its
scan. Two validation subjects choose the sweep or the step that a training keeps. The test
subjects, \CmpScansCobre{} of COBRE and \CmpScansNiak{} of ABIDE NIAK, give the tensors to be
completed, and every error of this section is measured on their scans. The COBRE test scans have
\(N_t=128\) frames, except one of 146, and the ABIDE NIAK test scans have 116 to 256, by site. Of
ABIDE's four sites, one, UCLA\_1, gives no training subject, so that it tests the transfer to
another population. The release of COBRE removes frames of high motion, and \CmpCobreScrubbed{} of
its test scans lack \CmpCobreRemovedLow{} to \CmpCobreRemovedHigh{} frames, which leaves jumps in
the time axis of all but one (supplementary material).

Each scan is brought to its standard scale by one mean and one standard deviation over all its
entries, as in~\cite{nguyen2026krettah}. Every mode is then padded to a power of two, to
\(\tilde N_x=\tilde N_y=\tilde N_z=\PadSide\) in space, which pads the modes \(x\) and \(z\), and
to \(\tilde N_t=128\) or 256 in time, with the spatial padding held at zero and the time-padded
frames left free. Facts about a single scan are quoted on the \emph{running scan}, one of the
COBRE test scans.
\begin{figure}[!t]
\centering
\begin{tikzpicture}[x=1mm,y=1mm,lab/.style={font=\footnotesize}]
  \node[lab,anchor=west,inner sep=0] at (0,2) {(a) $\tF$, the truth};
  \node[anchor=north west,inner sep=0] at (0,0) {\includegraphics{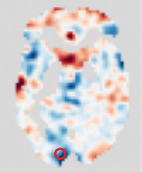}};
  \node[lab,anchor=west,inner sep=0] at (25.5,2) {(b) observed};
  \node[anchor=north west,inner sep=0] at (25.5,0) {\includegraphics{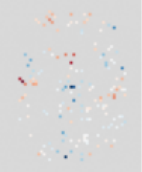}};
  \node[lab,anchor=west,inner sep=0] at (51,2) {(c) the completion};
  \node[anchor=north west,inner sep=0] at (51,0) {\includegraphics{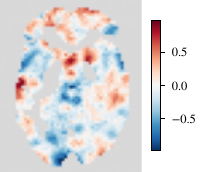}};
\node[anchor=north west,inner sep=0] at (0,-31) {\includegraphics{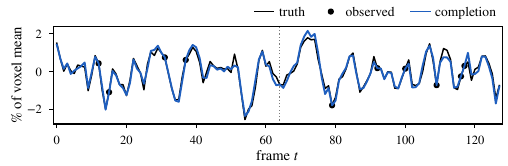}};
\node[lab,anchor=west,inner sep=0] at (0,-33.2) {(d) at the circled voxel};
\end{tikzpicture}
\caption{The completion by \cref{alg:iht} under the circuit at $\grvect{\theta}_0$ on the running scan at
$s=\PanelS$ and its best $k=\QftKDraw$, in slice $z=\PanelSlice$.
(a)~$\tF$ at $t=\PanelFrame$, as \% of $\tYm$; circled, the voxel of (d). (b)~The entries
observed at that frame; gray, missing. (c)~The completion, on the same color scale. (d)~$\tF$ over
time at the circled voxel; dotted, the frame of (a)--(c).}
\label{fig:recovery}
\end{figure}

\subsubsection{Masks and errors}
Each test scan is observed through one mask of \cref{ass:mar} at each $s\in\{0.1,0.3,0.5\}$, as in
published comparisons on fMRI~\cite{belyaeva2021access,nguyen2026krettah}. Every completion is
scored by $e_F$ of \eqref{eq:learning} and
by the normalized root-mean-square error of~\cite{nguyen2026krettah},
$\mathrm{NRMSE}:=\varepsilon(\hat{\tX})/\norm{\tY}$. Since the mean image dominates a scan, the
voxel-mean completion $\tY_0$, which recovers nothing of $\tF$, already has the small NRMSE of the
first row of \cref{tab:subjects}, with an $e_F$ above 1, so that only $e_F$ tells such a
completion from a good one.

\subsubsection{Methods}
The rows of \cref{tab:subjects} are the methods, in two blocks. The first holds the rows fitted to
the scan alone. The voxel-mean completion \(\tY_0\) is every method's start and a row of its own.
Six published low-rank solvers represent per-mode factorization (TMac), Tucker (MPCA), tensor train
(RTTC and TT-IHT), tubal rank (TNN) and a transform learned from the scan (ATNN). Two proposed rows
are \cref{alg:iht} under a fixed transform, the padded DCT-II and the circuit at
$\grvect{\theta}_0$, which is the padded DFT. The second block holds the rows trained on the
training subjects. A 3-D U-Net is the deep network of the comparison. The other proposed rows are
\cref{alg:iht} under trained members of three classes of \cref{fig:family}, namely the
phases~(b), trained by Adam, and the freed gates of the QFT wiring~(c) and of the DCT-IV
wiring~(h), trained by alternating minimization, and the dense reference is trained and tuned as
the circuits are. A seventh low-rank solver, t-CTV~\cite{wang2023tctv}, adds a smoothness prior to
the tubal rank, and since the two datasets are already smoothed in space, its rows are given in the
supplementary material.

\begin{figure*}[!t]
\centering
\includegraphics[width=\textwidth]{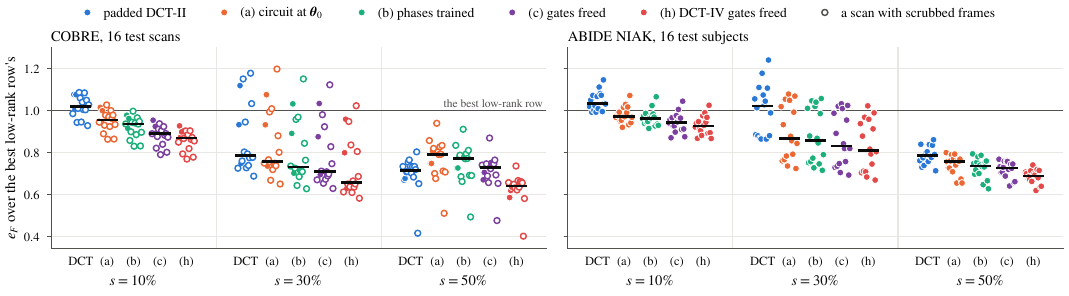}
\caption{The $e_F$ of each proposed row over the lowest $e_F$ of the low-rank rows of
\cref{tab:subjects} on the same scan and $s$. A dot is a test scan, a ring one with frames removed
by scrubbing, and a bar the median of its column; below 1, the row leads every low-rank row on that
scan.}
\label{fig:subjects}
\end{figure*}
\begin{figure}[!t]
\centering
\includegraphics{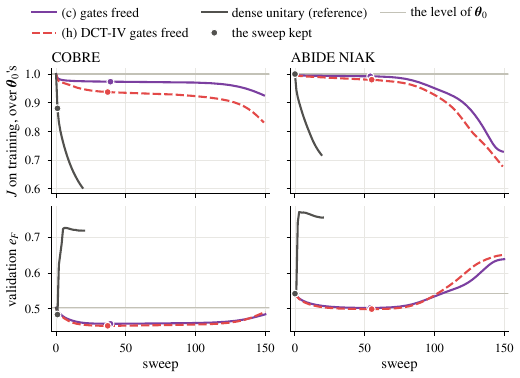}
\caption{The alternating minimization of \cref{alg:training}, sweep by sweep. Top, the objective
$J$ on the training tensors, over its value at $\grvect{\theta}_0$. Bottom, the validation $e_F$,
the mean over the validation subjects and the three $s$ after 10 steps of \cref{alg:iht}. A dot
marks the sweep that is kept.}
\label{fig:training}
\end{figure}

\subsubsection{Tuning and selection}
Each tuned method has a grid of 8 points of its parameters, calibrated on a scan outside the test
set, and for the proposed rows the grid is over the budget \(k\) of \cref{alg:iht} as a multiple
of \(|\Om|\). A method runs at most 300 steps, or 600 where it still improved on the calibration
scan (supplementary material). On a test scan, 5\% of the observed entries are held out, and the grid point with
the lowest $e_F$ on them is selected and rerun with all observed entries, so that the choice uses
no hidden entry of the scan.
\subsection{Unfreezing the Gates}
\label{sec:subjects}
\Cref{fig:recovery} shows one completion, under the circuit at $\grvect{\theta}_0$, and
\cref{tab:subjects} gives both errors of every row. In \cref{tab:subjects}, each step from (a) to
(b) to (c) lowers both errors in every column, and (h) lowers them further. From (a) to (h),
$e_F$ falls by \CmpLadderDropCobreLow{} to \CmpLadderDropCobreHigh\% on COBRE and by
\CmpLadderDropNiakLow{} to \CmpLadderDropNiakHigh\% on ABIDE NIAK.
The order holds scan by scan and on the unseen site, since the three trained rows are ahead of (a)
on every test scan at every $s$, but for (c) on one ABIDE NIAK subject at $s=0.5$ (supplementary
material). The \CmpTrainedScansSeen{} ABIDE NIAK scans and the COBRE scan of more than 128 frames
take a time block of size 256, at which no class was trained, so that they keep
$\grvect{\theta}_0$ on time and their gain is that of the spatial blocks.

\Cref{fig:training} follows the alternating minimization of (c), (h) and the dense reference. In
its top row, $J$ falls at every sweep, as \cref{prop:nesting} states, and fastest for the
reference. In its bottom row, the validation error does not follow. The reference is best after
one sweep on COBRE and at $\grvect{\theta}_0$ on ABIDE NIAK, where its row of \cref{tab:subjects}
is thus (a)'s, and the freed gates improve for tens of sweeps and then worsen, so that the kept
sweep, marked by a dot, is not the last.
The rise is not overfitting, since $e_F$ rises on the training tensors as well while $J$ falls on
the validation ones, and its cause is taken up in \cref{sec:ablations}.
On COBRE, the reference's row of \cref{tab:subjects} is behind every circuit row at $s=0.1$,
between (c) and (h) at $s=0.3$, and the lowest at $s=0.5$.

\subsection{Comparison With Other Methods}
\label{sec:comparison}
\Cref{tab:subjects} compares the means. At $s=0.1$, its lowest row is (h) on COBRE and the U-Net on
ABIDE NIAK, where (h) is second. From $s=0.3$, (h) is the lowest row in every column but those of
$s=0.5$ on COBRE, where the dense reference is lowest and (h) second. \Cref{fig:subjects} makes the
comparison scan by scan, as the $e_F$ of each proposed row over that of the best low-rank row of
\cref{tab:subjects}. The column of (h) lies below 1 on \CmpDctBelowCobreTen, \CmpDctBelowCobreThirty{}
and \CmpDctBelowCobreFifty{} of COBRE's \CmpScansCobre{} test scans at $s=0.1$, $0.3$ and $0.5$, with
medians of \CmpDctOverLowrankCobreTen, \CmpDctOverLowrankCobreThirty{} and
\CmpDctOverLowrankCobreFifty, and on \CmpDctBelowNiakTen, \CmpDctBelowNiakThirty{} and
\CmpDctBelowNiakFifty{} of ABIDE NIAK's \CmpScansNiak, with medians of \CmpDctOverLowrankNiakTen,
\CmpDctOverLowrankNiakThirty{} and \CmpDctOverLowrankNiakFifty, so that the lead over the low-rank
rows grows with $s$. With its smoothness prior, t-CTV is lower than every row of \cref{tab:subjects}
at $s=0.1$ on both datasets, ties (h) in $e_F$ on ABIDE NIAK at $s=0.3$ and is behind (h) in the
other columns (supplementary material).

\subsection{Padding and the Bound}
\label{sec:ablations}
\label{sec:analysis-checks}
On the running scan, zero-padding lowers $e_F$ under both fixed bases at every $s$, and at $s=0.1$
and $0.3$ by more than the choice of the basis changes it. At $s=0.3$, padding the DFT from the
scan's own size to $\PadSide^3$ takes $e_F$ from \DftFluctThirty{} to \QftFluctThirty, and the
DCT-II from \DctFluctThirty{} to \DctPadFluctThirty{} (supplementary material).
The padding is also behind the late rise of the validation error in \cref{fig:training}. The blocks
of the two zero-padded modes, \(x\) and \(z\), turn into transforms of the native size, which lowers
$J$, and with those blocks set back to $\grvect{\theta}_0$ the last transform completes as
$\grvect{\theta}_0$ does or better (supplementary material).

On the running scan, the fluctuation is neither low rank nor sparse. \FluctOutsideRankSixteen{} of
the energy of $[\tF]_{(t)}$ lies outside its sixteen largest singular values, and $99\%$ of its
energy under the DFT needs \DftFluctNeedNN{} of the coefficients, against \DftScanNeedNN{} for the
whole scan. At $k=|\Om|/2$ and $s=0.1$ the kept coefficients hold \DftFluctShareHalfTen{} of
$\tF$, so that \cref{ass:sparsity} holds only in part.

The bound of \cref{thm:bound} is measured on the completions of the \BoundClasses{} circuit classes
of \cref{tab:subjects}, on \BoundScansCobre{} of COBRE's \BoundScoredCobre{} test scans and
\BoundScansNiak{} of ABIDE NIAK's \BoundScoredNiak{} (supplementary material). It holds on each of
the \BoundCells{} completions and is loose, at \BoundRatioLow{} to \BoundRatioHigh{} times
\(e_F\). It still orders two classes on one scan and \(s\) as \(e_F\) does in \BoundPairsAgree{} of
\BoundPairs{} pairs.
\section{Conclusion}
\label{sec:conclusion}
This paper trained the gates of two fast-transform circuits, those of the DFT and of the DCT-IV,
and used the resulting unitary transforms as sparsifying bases for the completion of fMRI scans by
iterative hard thresholding. Three findings follow on the two smoothed datasets. First, unfreezing
helps at every stage. Each step from the fixed circuit to the trained phases to the freed gates
lowers both errors in every column of \cref{tab:subjects}, whose test subjects no training saw, and
from (a) to (h) $e_F$ falls by \CmpLadderDropCobreLow{} to \CmpLadderDropCobreHigh\% on COBRE and by
\CmpLadderDropNiakLow{} to \CmpLadderDropNiakHigh\% on ABIDE NIAK. Second, the structured circuit
holds against the unstructured reference. With $24n_m^2-16$ real parameters per mode against
$4^{n_m}$, the freed gates of the DCT-IV wiring are ahead of the dense reference in five of the six
columns of \cref{tab:subjects} and behind it at $s=0.5$ on COBRE. Third, the same circuit leads the
low-rank rows of \cref{tab:subjects} on all but one test scan of each dataset at $s=0.3$ and on
every test scan at $s=0.5$. At $s=0.1$, the smoothness prior of t-CTV leads, as does the U-Net on
ABIDE NIAK.

Three limits qualify these findings. The lead does not hold without smoothing. On ABIDE C-PAC, the
same ABIDE subjects with neither smoothing nor filtering, the best proposed row is ahead of the
low-rank rows run there on none of the \CmpScansCpac{} subjects at any $s$, with the classes
trained on five subjects of C-PAC itself, and the U-Net is the lowest row from $s=0.3$
(supplementary material). Next, entries missing at random are the protocol of the published
comparisons and not how fMRI loses data, since frames of high motion are lost whole, as in the
release of COBRE. Last, a lower $J$ is not a better completion. In the late sweeps of
\cref{fig:training}, $J$ still falls while the completion error rises, and the bound of
\cref{thm:bound}, at \BoundRatioLow{} to \BoundRatioHigh{} times $e_F$, explains an error and does
not predict one.

Three directions follow. A smoothness term in the transform model is the first, since a smoothness
prior is what leads at $s=0.1$. The training can also be brought closer to the completion, by an
objective that accounts for the zero-padded modes, through which the late sweeps lower $J$, or by
training the gates on the unrolled completion error. Finally, missing patterns closer to those of
fMRI remain to be tested, namely whole frames, where the time transform alone must interpolate an
unobserved frame, and the $k$-$t$ trajectories of dynamic MRI, where the restoring step of
\eqref{eq:step} becomes a projection onto the measurements.

\section*{Acknowledgment}

S.~An's work was supported by JST SPRING, Japan, Grant Number JPMJSP2180. The authors thank
Jin-Guo~Liu, Zhongyi~Ni and Huanhai~Zhou of the Hong Kong University of Science and Technology
(Guangzhou) for discussions, and Duc Thien~Nguyen for the completion protocol and the baseline
implementations. The COBRE data are the NIAK-preprocessed release of~\cite{bellec2015cobre},
distributed under CC BY 4.0; the ABIDE data are from the Autism Brain Imaging Data
Exchange~\cite{dimartino2014abide}, obtained through the Neuro Bureau Preprocessing
Initiative~\cite{craddock2013pcp}.

The authors used Claude (Anthropic), mostly through Claude Code, in preparing this article. In all
sections and in the supplementary material, it was used to improve the language and clarity of the
authors' text. It was also used to develop and test the code, to prepare the figures and tables,
and to assist with and check the derivations, the proofs and the references. All content was
reviewed and verified by the authors, who take full responsibility for it.

\clearpage
\makeatletter
\let\maketitle\savedmaketitle
\let\@maketitle\saved@maketitle
\makeatother
\title{Supplementary Material for\\ ``Unfreezing Fast Transforms:\\
  Trainable Quantum Circuits for Tensor Completion''}
\author{Shiwen~An\qquad Konstantinos~Slavakis}
\markboth{}%
{An \MakeLowercase{\textit{et al.}}: Supplementary Material}
\maketitle
\setcounter{section}{0}
\renewcommand{\thesection}{S-\Roman{section}}
\renewcommand{\theHsection}{S.\arabic{section}}

\noindent A section, equation, figure, table or result cited by number without the prefix S is the
paper's; the equations and tables here number on from its last.

\section{DCT-IV Circuit, Gate Counts, and Rotation Steps}
\label{supp:dct4}
The factorization \eqref{eq:dct4factor} of the DCT-IV is derived below in matrix form, its factors
are decomposed into gates and counted, and the rotation steps of \cref{sec:procrustes} are derived.

\subsection{Factorization and Gates of the DCT-IV}

\emph{The matrix.} Let $\tau:=\pi/(4N)$ and $\psi_{a,b}:=(2a+1)(2b+1)\tau$, so that
$[\vect{C}_N^{\mathrm{IV}}]_{ab}=\sqrt{2/N}\cos\psi_{a,b}$ and every angle is an odd multiple of
$\tau$,
\begin{equation}
  \begin{aligned}
  &\vect{C}_N^{\mathrm{IV}}=\sqrt{\tfrac2N}\;\times\\
  &\setlength{\arraycolsep}{2.5pt}\begin{bmatrix}
  \cos\tau&\cos3\tau&\cdots&\cos(2N{-}1)\tau\\
  \cos3\tau&\cos9\tau&\cdots&\cos3(2N{-}1)\tau\\[-3pt]
  \vdots&\vdots&\ddots&\vdots\\
  \cos(2N{-}1)\tau&\cos3(2N{-}1)\tau&\cdots&\cos(2N{-}1)^2\tau
  \end{bmatrix}.
  \end{aligned}
  \label{supp:matrix}
\end{equation}
The DST-IV holds their sines, $[\vect{S}_N^{\mathrm{IV}}]_{ab}=\sqrt{2/N}\sin\psi_{a,b}$,
\begin{equation}
  \begin{aligned}
  &\vect{S}_N^{\mathrm{IV}}=\sqrt{\tfrac2N}\;\times\\
  &\setlength{\arraycolsep}{2.5pt}\begin{bmatrix}
  \sin\tau&\sin3\tau&\cdots&\sin(2N{-}1)\tau\\
  \sin3\tau&\sin9\tau&\cdots&\sin3(2N{-}1)\tau\\[-3pt]
  \vdots&\vdots&\ddots&\vdots\\
  \sin(2N{-}1)\tau&\sin3(2N{-}1)\tau&\cdots&\sin(2N{-}1)^2\tau
  \end{bmatrix}.
  \end{aligned}
  \label{supp:dst}
\end{equation}
As $\psi_{a,b}+\psi_{a,N-1-b}=(2a+1)\,2N\tau=(2a+1)\pi/2$, the cosine in column $N-1-b$ is the
sine in column $b$ up to a sign,
\begin{equation}
  [\vect{C}_N^{\mathrm{IV}}]_{a,\,N-1-b}=(-1)^{a}\,[\vect{S}_N^{\mathrm{IV}}]_{ab}.
  \label{supp:mirror}
\end{equation}

\emph{The four blocks.} The two permutations of \eqref{eq:dct4factor} split the rows of
\eqref{supp:matrix} by the parity of their index and its columns at $N/2$. Written out,
$\vect{P}_N^\top$ and $\vect{Q}_N=\vect{I}_{N/2}\oplus\vect{R}$ are
\begin{equation}
  \setlength{\arraycolsep}{1.6pt}
  \vect{P}_N^\top=\left[\begin{array}{ccccccc}
  1&0&0&0&\cdots&0&0\\
  0&0&1&0&\cdots&0&0\\[-3pt]
  \vdots&\vdots&\vdots&\vdots&&\vdots&\vdots\\
  0&0&0&0&\cdots&1&0\\\hline
  0&1&0&0&\cdots&0&0\\
  0&0&0&1&\cdots&0&0\\[-3pt]
  \vdots&\vdots&\vdots&\vdots&&\vdots&\vdots\\
  0&0&0&0&\cdots&0&1
  \end{array}\right],\;\;
  \vect{Q}_N=\left[\begin{array}{ccc|ccc}
  1&\cdots&0&0&\cdots&0\\[-3pt]
  \vdots&\ddots&\vdots&\vdots&&\vdots\\
  0&\cdots&1&0&\cdots&0\\\hline
  0&\cdots&0&0&\cdots&1\\[-3pt]
  \vdots&&\vdots&\vdots&\reflectbox{$\ddots$}&\vdots\\
  0&\cdots&0&1&\cdots&0
  \end{array}\right].
  \label{supp:perms}
\end{equation}
On the right of $\vect{C}_N^{\mathrm{IV}}$, $\vect{Q}_N$ reverses the order of the last $N/2$
columns, which by \eqref{supp:mirror} are the first $N/2$ columns of
$\vect{S}_N^{\mathrm{IV}}$ with the sign of every second row changed. On the left,
$\vect{P}_N^\top$ places the even rows above the odd rows, which gives four blocks,
\begin{equation}
  \begin{aligned}
  &\vect{P}_N^\top\vect{C}_N^{\mathrm{IV}}\vect{Q}_N=\sqrt{\tfrac2N}\;\times\\
  &\setlength{\arraycolsep}{2.5pt}\left[\begin{array}{ccc|ccc}
  \cos\tau&\cos3\tau&\cdots&\sin\tau&\sin3\tau&\cdots\\
  \cos5\tau&\cos15\tau&\cdots&\sin5\tau&\sin15\tau&\cdots\\[-3pt]
  \vdots&\vdots&\ddots&\vdots&\vdots&\ddots\\\hline
  \cos3\tau&\cos9\tau&\cdots&-\sin3\tau&-\sin9\tau&\cdots\\
  \cos7\tau&\cos21\tau&\cdots&-\sin7\tau&-\sin21\tau&\cdots\\[-3pt]
  \vdots&\vdots&\ddots&\vdots&\vdots&\ddots
  \end{array}\right].
  \end{aligned}
  \label{supp:permuted}
\end{equation}
In entry $(c,d)$, for $c,d\in\{0,\ldots,N/2-1\}$, the upper blocks hold the angle
$(4c+1)(2d+1)\tau$ and the lower blocks the angle $(4c+3)(2d+1)\tau$. The two lie on either side of
$\phi_{c,d}:=(4c+2)(2d+1)\tau$, at the distance $\delta_d=(2d+1)\tau$. By the addition formulas, the
four entries are therefore a product,
\begin{equation}
  \begin{aligned}
  &\begin{bmatrix}
  \cos(\phi_{c,d}-\delta_d)&\sin(\phi_{c,d}-\delta_d)\\
  \cos(\phi_{c,d}+\delta_d)&-\sin(\phi_{c,d}+\delta_d)
  \end{bmatrix}\\
  &\quad=\begin{bmatrix}\cos\phi_{c,d}&\sin\phi_{c,d}\\\cos\phi_{c,d}&-\sin\phi_{c,d}\end{bmatrix}
  \begin{bmatrix}\cos\delta_d&-\sin\delta_d\\\sin\delta_d&\cos\delta_d\end{bmatrix}.
  \end{aligned}
  \label{supp:entries}
\end{equation}
At half the size, \eqref{supp:matrix} and \eqref{supp:dst} hold $2\tau$ in place of $\tau$, so that
the first factor holds the entries $(c,d)$ of $\sqrt{N/4}\,\vect{C}_{N/2}^{\mathrm{IV}}$ and
$\sqrt{N/4}\,\vect{S}_{N/2}^{\mathrm{IV}}$. The second factor depends on the column $d$ alone, and
therefore multiplies the blocks from the right, with the diagonal matrices $\cos\grvect{\Delta}$
and $\sin\grvect{\Delta}$ of \cref{sec:dct4} in place of $\cos\delta_d$ and $\sin\delta_d$. In
blocks, \eqref{supp:permuted} is thus
\begin{equation}
  \vect{P}_N^\top\vect{C}_N^{\mathrm{IV}}\vect{Q}_N
  =\tfrac{1}{\sqrt2}\begin{bmatrix}\vect{C}_{N/2}^{\mathrm{IV}}&\vect{S}_{N/2}^{\mathrm{IV}}\\\vect{C}_{N/2}^{\mathrm{IV}}&-\vect{S}_{N/2}^{\mathrm{IV}}\end{bmatrix}
  \begin{bmatrix}\cos\grvect{\Delta}&-\sin\grvect{\Delta}\\\sin\grvect{\Delta}&\cos\grvect{\Delta}\end{bmatrix}.
  \label{supp:fourblocks}
\end{equation}

\emph{One level.} The last factor of \eqref{supp:fourblocks} is $\vect{A}_N$, and the sine block of
the first reduces to the cosine block. At size $N/2$, \eqref{supp:mirror} reads
$\vect{C}_{N/2}^{\mathrm{IV}}\vect{R}=\vect{D}\vect{S}_{N/2}^{\mathrm{IV}}$ with the reversal
$\vect{R}$ and the signs $\vect{D}$ of \cref{sec:dct4}, and hence
$\vect{S}_{N/2}^{\mathrm{IV}}=\vect{D}\vect{C}_{N/2}^{\mathrm{IV}}\vect{R}$ because
$\vect{D}^2=\vect{I}_{N/2}$. Since $\vect{P}_N\vect{P}_N^\top=\vect{I}_N$ and
$\vect{Q}_N^2=\vect{I}_N$, \eqref{supp:fourblocks} then composes \eqref{eq:dct4factor},
\begin{equation}
  \begin{aligned}
  \vect{C}_N^{\mathrm{IV}}
  &=\vect{P}_N\bigl(\vect{P}_N^\top\vect{C}_N^{\mathrm{IV}}\vect{Q}_N\bigr)\vect{Q}_N\\
  &=\vect{P}_N\,\tfrac{1}{\sqrt2}\begin{bmatrix}\vect{I}_{N/2}&\vect{I}_{N/2}\\\vect{I}_{N/2}&-\vect{I}_{N/2}\end{bmatrix}
    \begin{bmatrix}\vect{C}_{N/2}^{\mathrm{IV}}&\vect{0}\\\vect{0}&\vect{S}_{N/2}^{\mathrm{IV}}\end{bmatrix}\vect{A}_N\vect{Q}_N\\
  &=\vect{P}_N(\vect{H}\otimes\vect{I}_{N/2})(\vect{C}_{N/2}^{\mathrm{IV}}\oplus\vect{D}\vect{C}_{N/2}^{\mathrm{IV}}\vect{R})\vect{A}_N\vect{Q}_N\\
  &=\vect{P}_N(\vect{H}\otimes\vect{I}_{N/2})(\vect{I}_{N/2}\oplus\vect{D})(\vect{I}_2\otimes\vect{C}_{N/2}^{\mathrm{IV}})\\
  &\qquad(\vect{I}_{N/2}\oplus\vect{R})\vect{A}_N\vect{Q}_N.
  \end{aligned}
  \label{supp:butterfly}
\end{equation}
Both halves pass through the same matrix $\vect{C}_{N/2}^{\mathrm{IV}}$, so that one circuit of half
the size serves both.

\emph{The gates.} Read from right to left, the factors of \eqref{eq:dct4factor} are the blocks of
\cref{fig:family}(e) from left to right, and each of them is a product of gates. Wire 1 carries the
first bit of an index, which tells the two halves of a vector apart, and wires $2,\ldots,n$ carry
the bits $b_2,\ldots,b_n$ of the index $d=\sum_{i=2}^{n}b_i2^{n-i}$ within a half. A factor
$\vect{G}\otimes\vect{I}_{N/2}$ therefore applies $\vect{G}$ to wire 1, a factor
$\vect{I}_2\otimes\vect{G}$ applies $\vect{G}$ to wires $2,\ldots,n$, and a factor
$\vect{I}_{N/2}\oplus\vect{G}$ applies $\vect{G}$ to wires $2,\ldots,n$ in the second half alone,
that is, where the bit of wire 1 is 1. Two factors are read off at once. The first,
$\vect{H}\otimes\vect{I}_{N/2}$, is the Hadamard $\vect{H}_1$, and the second,
$\vect{I}_2\otimes\vect{C}_{N/2}^{\mathrm{IV}}$, is the level of half the size on wires $2,\ldots,n$.
The other factors are products of controlled gates, where $(\vect{I}_2\oplus\vect{G})_{ij}$ applies
the one-wire gate $\vect{G}$ to wire $j$ where the bit of wire $i$ is 1, as the controlled rotation
of \cref{tab:gates} does. They are taken in turn, for $n\ge2$.

\emph{The reversals.} The reversal $\vect{R}$ exchanges the entries $d$ and $N/2-1-d$, and the bits
of $N/2-1-d$ are $1-b_2,\ldots,1-b_n$. It is therefore the NOT gate
$\vect{X}=\bigl(\begin{smallmatrix}0&1\\1&0\end{smallmatrix}\bigr)$ on every one of the wires
$2,\ldots,n$, and in the second half alone each NOT is a NOT controlled by wire 1,
\begin{equation}
  \begin{aligned}
  \vect{Q}_N=\vect{I}_{N/2}\oplus\vect{R}
  &=\vect{I}_{N/2}\oplus(\vect{X}\otimes\vect{X}\otimes\cdots\otimes\vect{X})\\
  &=\prod\nolimits_{i=2}^{n}(\vect{I}_2\oplus\vect{X})_{1i}.
  \end{aligned}
  \label{supp:cnot}
\end{equation}
The two reversals of \eqref{eq:dct4factor}, $\vect{Q}_N$ and $\vect{I}_{N/2}\oplus\vect{R}$, are the
same matrix, and each is thus $n-1$ controlled NOTs from wire 1 to the other wires.

\emph{The rotations.} The four blocks of $\vect{A}_N$ are diagonal, so that $\vect{A}_N$ mixes the
entries $d$ and $d+N/2$ alone, which differ in the bit of wire 1, and it rotates each such pair by
$\delta_d$. This is the rotation $\vect{R}_y(2\delta_d)$ of \cref{tab:gates} on wire 1, at an angle
that the other wires set. The angle is a sum over their bits,
$2\delta_d=(2d+1)\pi/(2N)=\pi/(2N)+\sum_{i=2}^{n}b_i\pi/2^{i}$, and a product of rotations is the
rotation by the sum of their angles. With $\vect{e}_d$ the standard basis vector of length $N/2$
whose entry $d$ is 1,
\begin{equation}
  \begin{aligned}
  \vect{A}_N&=\sum\nolimits_{d=0}^{N/2-1}\vect{R}_y(2\delta_d)\otimes\vect{e}_d\vect{e}_d^\top\\
  &=\sum\nolimits_{d=0}^{N/2-1}\Bigl[\vect{R}_y\bigl(\tfrac{\pi}{2N}\bigr)
    \prod\nolimits_{i=2}^{n}\vect{R}_y\bigl(\tfrac{\pi}{2^{i}}\bigr)^{b_i}\Bigr]\otimes\vect{e}_d\vect{e}_d^\top\\
  &=\bigl[\vect{R}_y\bigl(\tfrac{\pi}{2N}\bigr)\bigr]_1
    \prod\nolimits_{i=2}^{n}\bigl(\vect{I}_2\oplus\vect{R}_y\bigl(\tfrac{\pi}{2^{i}}\bigr)\bigr)_{i1}.
  \end{aligned}
  \label{supp:ry}
\end{equation}
The rotation by $\pi/(2N)$ acts at every $d$ and is a gate on wire 1. The rotation by $\pi/2^{i}$
acts where $b_i=1$ and is a rotation of wire 1 controlled by wire $i$. The factor $\vect{A}_N$ is
thus one rotation and $n-1$ controlled rotations, which commute.

\emph{The sign.} The diagonal of $\vect{D}$ is $1,-1,1,-1,\ldots$, so that the sign depends on the
last bit of the index alone, which wire $n$ carries. With $\vect{Z}=\diag(1,-1)$, the factor is one
controlled sign between wires 1 and $n$,
\begin{equation}
  \vect{I}_{N/2}\oplus\vect{D}=\vect{I}_{N/2}\oplus(\vect{I}_{N/4}\otimes\vect{Z})
  =(\vect{I}_2\oplus\vect{Z})_{1n}.
  \label{supp:cz}
\end{equation}

\emph{The order of the output.} The permutation $\vect{P}_N$ takes no gate, because it only places
the bit of wire 1 last in the row index. Left out at every level, it leaves bit $a_{n+1-i}$ of the
row index on wire $i$, which is the bit reversal of \cref{fig:family}(f). The last bit of the index
that $\vect{D}$ signs is then on wire 2 and not on wire $n$, so that the controlled sign of each
level joins its first two wires, as $(\vect{I}_2\oplus\vect{Z})_{12}$. In \cref{fig:family}(f), the
gates of the first level stand under the brackets that name their factors.

\subsection{Gate Counts and Complexity}

\emph{The gate count.} Let $\#(\vect{F})$ be the number of gates of a matrix $\vect{F}$. By
\eqref{supp:cnot}, \eqref{supp:ry} and \eqref{supp:cz}, for $n\ge2$,
\begin{equation}
  \begin{aligned}
  \#(\vect{Q}_N)&=\#(\vect{I}_{N/2}\oplus\vect{R})=n-1,\qquad\#(\vect{A}_N)=n,\\
  \#(\vect{I}_{N/2}\oplus\vect{D})&=\#(\vect{H}\otimes\vect{I}_{N/2})=1,
  \end{aligned}
  \label{supp:level}
\end{equation}
and $\#(\vect{C}_2^{\mathrm{IV}})=2$, since \eqref{eq:dct4factor} at $n=1$ is
$\vect{C}_2^{\mathrm{IV}}=\vect{H}\vect{R}_y(\pi/4)$. Summed over the factors of
\eqref{eq:dct4factor} and then over the levels, the gates and the rotations among them are
\begin{equation}
  \begin{aligned}
  \#(\vect{C}_N^{\mathrm{IV}})&=\#(\vect{C}_{N/2}^{\mathrm{IV}})+3n=\tfrac32n(n+1)-1,\\
  \sum\nolimits_{j=1}^{n}\#(\vect{A}_{2^j})&=\sum\nolimits_{j=1}^{n}j=\tfrac12n(n+1).
  \end{aligned}
  \label{eq:dct4gates}
\end{equation}

\begin{table}[!t]
\caption{Gates, real parameters (space) and multiplications of one application (computation) of
each class on a mode of length $N$, with $n=\log_2N$.}
\label{tab:complexity}
\centering\footnotesize
\setlength{\tabcolsep}{2.8pt}
\begin{tabular}{@{}lccc@{}}
\toprule
class & gates & real parameters & multiplications \\
\midrule
(b) phases & $\tfrac12n(n+1)$ & $\tfrac12n(n-1)$ & $2n^2N$ \\
(c) freed gates & $\tfrac12n(n+1)$ & $4n(2n-1)$ & $2n^2N$ \\
(g) DCT-IV angles & $\tfrac32n(n+1)-1$ & $\tfrac12n(n+1)$ & $2(3n^2+n-2)N$ \\
(h) DCT-IV freed gates & $\tfrac32n(n+1)-1$ & $24n^2-16$ & $2(3n^2+n-2)N$ \\
order in $N$ & $O(\log^2N)$ & $O(\log^2N)$ & $O(N\log^2N)$ \\
\midrule
(d) dense reference & one matrix & $N^2$ & $N^2$ \\
\bottomrule
\end{tabular}
\end{table}
\emph{The parameters and the cost.} In \cref{tab:complexity}, the QFT wiring has $n$ one-wire and
$n(n-1)/2$ two-wire gates (\cref{sec:qft}), and the DCT-IV wiring has
$\#(\vect{C}_N^{\mathrm{IV}})$ gates, $2n$ of them one-wire (\cref{fig:family}(f)). Class (b) has
one phase per two-wire gate and (g) one angle per rotation, and (c) and (h) have 4 or 16 real
parameters per one-wire or two-wire gate. Such a gate takes at most $2N$ or $4N$ multiplications,
and a dense block $N^2$. On a padded tensor of $D$ entries, the block of mode $m$ acts on
$D/\tilde N_m$ fibers, so that the transform costs $O(D\sum_m\log^2\tilde N_m)$ with circuits and
$O(D\sum_m\tilde N_m)$ with dense blocks, against $O(D\log D)$ for the FFT.

\subsection{Rotation Steps}
\label{supp:rotation}
The reductions \eqref{eq:code}--\eqref{eq:als} and the closed-form rotation steps of
\cref{tab:gates} are derived below. Throughout, a separable $\Uop$ with unitary factors is unitary,
so that $\norm{\Uop(\tX)}=\norm{\tX}$.

\emph{The mode trace.} Hold any tensors $\tC=(\tC_{i,k})$ and every mode $m'\ne m$ fixed, with the
mean $\bar{\tC}_i:=\frac{1}{|\symcal{K}|}\sum_{k\in\symcal{K}}\tC_{i,k}$ (in sweep $r$,
$\tC_{i,k}=\Hard_k(\Uop_{\grvect{\theta}^{(r-1)}}(\tX_i))$, which gives \eqref{eq:code}) and the
$\tZ_i$ and $\vect{M}_m$ of \cref{alg:training}. Since every gate and mode block moves among the
unitaries, $\norm{\Uop(\tX_i)-\tC_{i,k}}^2=\norm{\tX_i}^2+\norm{\tC_{i,k}}^2
-2\re\innerp{\tC_{i,k}}{\Uop(\tX_i)}$. With
$c_0:=1+\sum_{i,k}\norm{\tC_{i,k}}^2/(S|\symcal{K}|\norm{\tX_i}^2)$,
\begin{equation}
  \begin{aligned}
  &\frac{1}{S|\symcal{K}|}\sum_{i=1}^{S}\sum_{k\in\symcal{K}}
    \frac{\norm{\Uop(\tX_i)-\tC_{i,k}}^2}{\norm{\tX_i}^2}\\
  &\quad=c_0-\frac2S\sum_{i=1}^{S}
    \frac{\re\innerp{\bar{\tC}_i}{\Uop(\tX_i)}}{\norm{\tX_i}^2}\\
  &\quad=c_0-\frac2S\sum_{i=1}^{S}
    \frac{\re\Tr\bigl([\bar{\tC}_i]_{(m)}^{\hermconj}\mU_m[\tZ_i]_{(m)}\bigr)}{\norm{\tX_i}^2}\\
  &\quad=c_0-\frac2S\,\re\Tr\bigl(\vect{M}_m^{\hermconj}\mU_m\bigr),
  \end{aligned}
  \label{supp:trace}
\end{equation}
where the first equality uses the linearity of the inner product in $\tC_{i,k}$, the second uses
$[\Uop(\tX_i)]_{(m)}=\mU_m[\tZ_i]_{(m)}$, and the third uses the cyclicity of the trace and
\eqref{eq:modemat}. Expanding $\norm{\Uop(\tX_i)-\bar{\tC}_i}^2$ in the same way shows that the sum
in the first line of \eqref{eq:als} equals $S$ times \eqref{supp:trace} up to a constant free of
$\Uop$. Since $c_0$ and $\vect{M}_m$ do not depend on $\mU_m$, minimizing \eqref{supp:trace} over
$\mU_m$, or over one gate of $\mU_m$, is equivalent to maximizing
$\re\Tr(\vect{M}_m^{\hermconj}\mU_m)$.

\emph{The gate environment.} Every trained gate $\vect{G}_\ell$ occurs once in the circuit of mode
$m$. Permuting the wires so that the wires of gate $\ell$ stand first writes
$\mU_m=\vect{A}_\ell(\vect{G}_\ell\otimes\vect{I})\vect{B}_\ell$, where $\vect{I}$ is the identity
on the untouched wires, and $\vect{B}_\ell$ and $\vect{A}_\ell$ are the products of the gates
before and after $\vect{G}_\ell$, at their latest values, together with the wire permutation and
its inverse. Neither contains $\vect{G}_\ell$. Let $g_{ab}$ be the entries of $\vect{G}_\ell$, and
partition $\vect{A}_\ell^{\hermconj}\vect{M}_m\vect{B}_\ell^{\hermconj}$ into equal blocks
$\vect{E}_{ab}$ of the size of $\vect{I}$, one per entry of $\vect{G}_\ell$, so that block $(a,b)$
of $\vect{G}_\ell\otimes\vect{I}$ is $g_{ab}\vect{I}$. For a one-wire gate, the product
$(\vect{A}_\ell^{\hermconj}\vect{M}_m\vect{B}_\ell^{\hermconj})^{\hermconj}
(\vect{G}_\ell\otimes\vect{I})$ is
\begin{equation}
  \setlength{\arraycolsep}{2.5pt}
  \begin{aligned}
  &\begin{bmatrix}\vect{E}_{11}&\vect{E}_{12}\\\vect{E}_{21}&\vect{E}_{22}\end{bmatrix}^{\hermconj}
   \begin{bmatrix}g_{11}\vect{I}&g_{12}\vect{I}\\g_{21}\vect{I}&g_{22}\vect{I}\end{bmatrix}\\
  &\quad=\begin{bmatrix}
   g_{11}\vect{E}_{11}^{\hermconj}+g_{21}\vect{E}_{21}^{\hermconj}
   &g_{12}\vect{E}_{11}^{\hermconj}+g_{22}\vect{E}_{21}^{\hermconj}\\
   g_{11}\vect{E}_{12}^{\hermconj}+g_{21}\vect{E}_{22}^{\hermconj}
   &g_{12}\vect{E}_{12}^{\hermconj}+g_{22}\vect{E}_{22}^{\hermconj}
   \end{bmatrix},
  \end{aligned}
  \label{supp:envblocks}
\end{equation}
whose diagonal blocks have the traces
$g_{11}\Tr\vect{E}_{11}^{\hermconj}+g_{21}\Tr\vect{E}_{21}^{\hermconj}$ and
$g_{12}\Tr\vect{E}_{12}^{\hermconj}+g_{22}\Tr\vect{E}_{22}^{\hermconj}$. At either gate size
($2\times2$ or $4\times4$), let the environment $\vect{M}_{m,\ell}$ have the entries
$m_{ab}:=\Tr\vect{E}_{ab}$, the partial trace over the untouched wires. By the cyclicity of the
trace,
\begin{equation}
  \begin{aligned}
  \re\Tr(\vect{M}_m^{\hermconj}\mU_m)
  &=\re\Tr\bigl((\vect{A}_\ell^{\hermconj}\vect{M}_m\vect{B}_\ell^{\hermconj})^{\hermconj}
    (\vect{G}_\ell\otimes\vect{I})\bigr)\\
  &=\re\sum\nolimits_{a,b}g_{ab}\Tr\vect{E}_{ab}^{\hermconj}
   =\re\Tr(\vect{M}_{m,\ell}^{\hermconj}\vect{G}_\ell),
  \end{aligned}
  \label{eq:gate}
\end{equation}
because $\Tr\vect{E}_{ab}^{\hermconj}$ is the conjugate of $m_{ab}$, which is entry $(b,a)$ of
$\vect{M}_{m,\ell}^{\hermconj}$. Minimizing \eqref{supp:trace} over $\vect{G}_\ell$ is thus
equivalent to maximizing $\re\Tr(\vect{M}_{m,\ell}^{\hermconj}\vect{G}_\ell)$, which gives the
second line of \eqref{eq:als}.

\emph{The polar factor and zero-padded modes.} For any square matrix $\vect{M}$ with singular value
decomposition $\vect{M}=\sum_j\sigma_j\vect{p}_j\vect{q}_j^{\hermconj}$ ($\sigma_j\ge0$, with
orthonormal bases $\{\vect{p}_j\}$ and $\{\vect{q}_j\}$) and any unitary $\vect{G}$ of the same
size, the vectors $\vect{p}_j$ and $\vect{G}\vect{q}_j$ have unit norm, so that
\begin{equation}
  \re\Tr(\vect{M}^{\hermconj}\vect{G})
  =\sum_j\sigma_j\re(\vect{p}_j^{\hermconj}\vect{G}\vect{q}_j)\le\sum_j\sigma_j,
  \label{eq:polar}
\end{equation}
with equality if and only if $\vect{G}\vect{q}_j=\vect{p}_j$ wherever $\sigma_j>0$. The polar
factor $\vect{G}=\sum_j\vect{p}_j\vect{q}_j^{\hermconj}$ of any SVD is therefore a maximizer over
the unitaries, whatever the rank of $\vect{M}$, and the unique one when $\vect{M}$ has full rank.
Setting $(\vect{M},\vect{G})=(\vect{M}_{m,\ell},\vect{G}_\ell)$ in \eqref{eq:gate} gives the step
of a freed gate in classes~(c) and~(h), and setting $(\vect{M},\vect{G})=(\vect{M}_m,\mU_m)$ in
\eqref{supp:trace} gives the step of the dense reference. On a zero-padded mode, the rows of
$[\tZ_i]_{(m)}$ past $N_m$ vanish, and with them the columns of $\vect{M}_m$ past $N_m$, so
$\vect{M}_m$ is not of full rank. With $\vect{M}_m'$ and $\mU_m'$ the first $N_m$ columns of
$\vect{M}_m$ and $\mU_m$, and $\mU_m''$ the remaining columns of $\mU_m$,
\begin{equation}
  \setlength{\arraycolsep}{2.5pt}
  \vect{M}_m^{\hermconj}\mU_m=
  \begin{bmatrix}\vect{M}_m'^{\hermconj}\\\vect{0}\end{bmatrix}
  \begin{bmatrix}\mU_m'&\mU_m''\end{bmatrix}
  =\begin{bmatrix}\vect{M}_m'^{\hermconj}\mU_m'&\vect{M}_m'^{\hermconj}\mU_m''\\
   \vect{0}&\vect{0}\end{bmatrix},
  \label{supp:padblock}
\end{equation}
whose trace $\Tr(\vect{M}_m'^{\hermconj}\mU_m')$ reads the first $N_m$ columns of $\mU_m$ alone,
as $J$ and \cref{alg:iht} do (\cref{supp:sweeps}), leaving $\mU_m''$ undetermined while any polar
factor still attains $\sum_j\sigma_j$.

\emph{The controlled phase.} In class~(b), a controlled phase
$\vect{G}_\ell=\grvect{\Phi}(\theta_\ell)=\diag(1,1,1,e^{\mathrm{i}\theta_\ell})$ of \eqref{eq:qft}
moves in its last diagonal entry alone, so \eqref{eq:polar} does not apply. Against its $4\times4$
environment $\vect{M}_{m,\ell}=(m_{ab})$,
\begin{equation}
  \setlength{\arraycolsep}{2.5pt}
  \begin{aligned}
  &\re\Tr\left(
   \begin{bmatrix}m_{11}&m_{12}&m_{13}&m_{14}\\m_{21}&m_{22}&m_{23}&m_{24}\\
   m_{31}&m_{32}&m_{33}&m_{34}\\m_{41}&m_{42}&m_{43}&m_{44}\end{bmatrix}^{\hermconj}
   \begin{bmatrix}1&0&0&0\\0&1&0&0\\0&0&1&0\\0&0&0&e^{\mathrm{i}\theta_\ell}\end{bmatrix}\right)\\
  &\quad=\re(m_{11}+m_{22}+m_{33})+|m_{44}|\cos(\theta_\ell-\arg m_{44}),
  \end{aligned}
  \label{supp:phase}
\end{equation}
because the conjugate of $m_{44}$ times $e^{\mathrm{i}\theta_\ell}$ is
$|m_{44}|e^{\mathrm{i}(\theta_\ell-\arg m_{44})}$. The trace is largest at
$\theta_\ell=\arg m_{44}=\arg[\vect{M}_{m,\ell}]_{44}$, which gives the phase step of
\cref{tab:gates}.

\section{Proofs}
\label{app:proofs}
\begin{proof}[\normalfont\bfseries Proof of \cref{prop:nesting}]
The proof casts \cref{alg:training} as block coordinate descent on an auxiliary objective over the
thresholded tensors and the gates or mode blocks.

\emph{Step 1: $J$ as a minimum over $k$-sparse codes.} For $k$-sparse tensors $\tC_{i,k}$, called
codes, collected as $\tC=(\tC_{i,k})$, define
\begin{equation}
  \begin{aligned}
  \bar J(\Uop,\tC)&:=\frac{1}{S|\symcal{K}|}\sum_{i=1}^{S}\sum_{k\in\symcal{K}}
    \frac{\norm{\Uop(\tX_i)-\tC_{i,k}}^2}{\norm{\tX_i}^2},\\
  \tC_{i,k}(\Uop)&:=\Hard_k(\Uop(\tX_i)),\\
  J(\Uop)&=\min_{\tC}\bar J(\Uop,\tC)=\bar J\bigl(\Uop,\tC(\Uop)\bigr).
  \end{aligned}
  \label{supp:jbar}
\end{equation}
The last line holds because $\Hard_k(\Uop(\tX_i))$ is a $k$-sparse tensor nearest to
$\Uop(\tX_i)$ (\cref{sec:iht}). With $\Uop^{(r)}:=\Uop_{\grvect{\theta}^{(r)}}$, the thresholding
\eqref{eq:code} at the start of sweep $r$ evaluates the minimizer
$\tC^{(r-1)}:=\tC(\Uop^{(r-1)})$.

\emph{Step 2: exact block descent across the rotation steps.} With $\tC^{(r-1)}$ held fixed,
$\bar J(\Uop,\tC^{(r-1)})$ is the left-hand side of \eqref{supp:trace}. Sweep $r$ applies a
sequence of $Q$ rotation steps from $\Uop^{(r,0)}:=\Uop^{(r-1)}$ to $\Uop^{(r,Q)}:=\Uop^{(r)}$,
where step $q\in\{1,\ldots,Q\}$ updates one trained gate $\vect{G}_\ell$ (in classes~(b), (c)
and~(h)) or one mode matrix $\mU_m$ (for the dense reference) while holding all other gates and
modes at $\Uop^{(r,q-1)}$. By \eqref{supp:trace}, \eqref{eq:gate}, \eqref{eq:polar} and
\eqref{supp:phase} in \cref{supp:rotation}, each rotation step of \cref{tab:gates} maximizes
$\re\Tr(\vect{M}_{m,\ell}^{\hermconj}\vect{G}_\ell)$ over that gate, or
$\re\Tr(\vect{M}_m^{\hermconj}\mU_m)$ over $\mU_m$, and therefore minimizes
$\bar J(\,\cdot\,,\tC^{(r-1)})$ over the updated block:
\begin{equation}
  \bar J\bigl(\Uop^{(r,q)},\tC^{(r-1)}\bigr)\le\bar J\bigl(\Uop^{(r,q-1)},\tC^{(r-1)}\bigr),
  \quad q=1,\ldots,Q.
  \label{supp:qstep}
\end{equation}

\emph{Step 3: monotonicity and convergence.} Chaining \eqref{supp:qstep} from $q=1$ to $Q$ and
applying \eqref{supp:jbar} at both ends gives
\begin{equation}
  \begin{aligned}
  J(\Uop^{(r)})&\overset{\eqref{supp:jbar}}{\le}\bar J(\Uop^{(r)},\tC^{(r-1)})
  \overset{\eqref{supp:qstep}}{\le}\bar J(\Uop^{(r-1)},\tC^{(r-1)})\\
  &\overset{\eqref{supp:jbar}}{=}J(\Uop^{(r-1)}),
  \end{aligned}
  \label{supp:sweep}
\end{equation}
which establishes \eqref{eq:descent}. Since the sequence $J(\Uop^{(r)})$ is nonincreasing and
bounded below by $0$, it converges as $r\to\infty$.
\end{proof}

\begin{proof}[\normalfont\bfseries Proof of \cref{thm:bound}]
The padded error is split into a difference of $k$-sparse approximations and a residual, and
bounded on $\tilde\Om$ and $\tilde\Om^c$.

\emph{Error decomposition.} Let $\symbfcal{S}:=\Uop^{\hermconj}(\Hard_k(\Uop(\tX)))$ and
$\symbfcal{S}^\star:=\Uop^{\hermconj}(\Hard_k(\Uop(\tX^\star)))$ be the tensors with $k$-sparse
coefficients nearest to $\tX$ and $\tX^\star$, so that $\tD=\symbfcal{S}-\symbfcal{S}^\star$.
Since $\Uop$ is unitary, $\norm{\tX-\symbfcal{S}}=\norm{\Uop(\tX)-\Hard_k(\Uop(\tX))}=\rho$ and
$\norm{\tX^\star-\symbfcal{S}^\star}=\tau$. Splitting the padded error
$\symbfcal{R}:=\tX-\tX^\star$ as $\symbfcal{R}=\tD+\symbfcal{W}$ gives, by the triangle
inequality,
\begin{equation}
  \begin{aligned}
  \symbfcal{W}&:=\symbfcal{R}-\tD=(\tX-\symbfcal{S})-(\tX^\star-\symbfcal{S}^\star),\\
  \norm{\symbfcal{W}}&\le\norm{\tX-\symbfcal{S}}+\norm{\tX^\star-\symbfcal{S}^\star}=\rho+\tau.
  \end{aligned}
  \label{supp:w}
\end{equation}

\emph{Step 1: the error vanishes on $\tilde\Om$.} An extension $\tX^\star$ agrees with $\tY$ on
$\Om$ and vanishes on $\Pi_0$, and any feasible $\tX$ satisfies \eqref{eq:problem}, so
\begin{equation}
  P_{\tilde\Om}(\tX^\star)=E(P_\Om(\tY))=P_{\tilde\Om}(\tX)
  \ \Longrightarrow\
  P_{\tilde\Om}(\symbfcal{R})=0.
  \label{supp:zero}
\end{equation}

\emph{Step 2: the left inequality of \eqref{eq:hidden}.} Since $E^\top(\tX^\star)=\tY$ and
$\Om\subseteq\tilde\Om$, $E^\top(\tX)-\tY=E^\top(\symbfcal{R})$ vanishes on $\Om$ by
\eqref{supp:zero}. As $E^\top$ only drops the padded entries,
\begin{equation}
  \norm{P_{\Om^c}(E^\top(\tX)-\tY)}=\norm{P_{\Om^c}(E^\top(\symbfcal{R}))}
  =\norm{E^\top(\symbfcal{R})}\le\norm{\symbfcal{R}},
  \label{supp:left}
\end{equation}
with equality when no padded entry is free ($\Pi_0=\Pi$), since $\symbfcal{R}$ vanishes on $\Pi_0$.

\emph{Step 3: the right inequality of \eqref{eq:hidden}.} Write $P:=P_{\tilde\Om}$ and
$P^c:=\Id-P=P_{\tilde\Om^c}$ for the orthogonal projections onto $\tilde\Om$ and $\tilde\Om^c$. If
$\tD=0$, then $\symbfcal{R}=\symbfcal{W}$, $\alpha=1$, and \eqref{supp:w} gives the claim.
Otherwise, $\alpha=\norm{P(\tD)}^2/\norm{\tD}^2\in(0,1]$, and $P(\symbfcal{R})=0$ from
\eqref{supp:zero} gives
\begin{equation}
  \begin{aligned}
  P(\tD)&=P(\symbfcal{R})-P(\symbfcal{W})=-P(\symbfcal{W}),\\
  \norm{P^c(\tD)}^2&=(1-\alpha)\norm{\tD}^2
    =\tfrac{1-\alpha}{\alpha}\norm{P(\tD)}^2
    =\tfrac{1-\alpha}{\alpha}\norm{P(\symbfcal{W})}^2.
  \end{aligned}
  \label{supp:alpha}
\end{equation}
Since $\symbfcal{R}=P^c(\symbfcal{R})=P^c(\symbfcal{W})+P^c(\tD)$ and
$\norm{P^c(\symbfcal{W})}^2+\norm{P(\symbfcal{W})}^2=\norm{\symbfcal{W}}^2$, the triangle and
Cauchy--Schwarz inequalities yield
\begin{equation}
  \begin{aligned}
  \norm{\symbfcal{R}}&=\norm{P^c(\symbfcal{W})+P^c(\tD)}
  \le\norm{P^c(\symbfcal{W})}+\norm{P^c(\tD)}\\
  &\overset{\eqref{supp:alpha}}{=}\norm{P^c(\symbfcal{W})}
    +\sqrt{\tfrac{1-\alpha}{\alpha}}\,\norm{P(\symbfcal{W})}\\
  &\le\sqrt{1+\tfrac{1-\alpha}{\alpha}}\,
    \sqrt{\norm{P^c(\symbfcal{W})}^2+\norm{P(\symbfcal{W})}^2}\\
  &=\frac{\norm{\symbfcal{W}}}{\sqrt{\alpha}}
  \overset{\eqref{supp:w}}{\le}\frac{\rho+\tau}{\sqrt{\alpha}},
  \end{aligned}
  \label{supp:right}
\end{equation}
which proves the right inequality of \eqref{eq:hidden}.
\end{proof}

\begin{proof}[\normalfont\bfseries Proof of \eqref{eq:link}]
Let $\vect{v}:=\mU_M\ones/\sqrt{\tilde N_M}$, so $\norm{\vect{v}}=1$ and the largest share of
\cref{sec:analysis-error} is $\kappa:=\max_j|v_j|^2\in(0,1]$. For $\hat{\tX}=E^\top(\tX_K)$ and
$\tX^\star=\bar{\tX}^\star+E(\tF)$, dividing \eqref{eq:hidden} by $\norm{P_{\Om^c}(\tF)}$ gives
\eqref{eq:link} once $\tau=d_k(\tX^\star;\Uop)$ is bounded, for every $k\ge L$, by
\begin{equation}
  d_k(\tX^\star;\Uop)\le d_{k-L}(E(\tF);\Uop)+\sqrt{1-\kappa}\,\norm{\bar{\tX}^\star}.
  \label{eq:meanbudget}
\end{equation}
First, $\symbfcal{C}_1:=\Hard_L(\Uop(\bar{\tX}^\star))$ and
$\symbfcal{C}_2:=\Hard_{k-L}(\Uop(E(\tF)))$ sum to a $k$-sparse tensor, so the optimality of
$\Hard_k$ and the triangle inequality give
\begin{equation}
  \begin{aligned}
  d_k(\tX^\star;\Uop)&\le\norm{\Uop(\tX^\star)-(\symbfcal{C}_1+\symbfcal{C}_2)}\\
  &\le d_L(\bar{\tX}^\star;\Uop)+d_{k-L}(E(\tF);\Uop).
  \end{aligned}
  \label{supp:ksplit}
\end{equation}
Second, every mode-$M$ fiber of $\bar{\tX}^\star$ is constant---equal to the mean of its fiber of
$\tY$ on the native and free time-padded entries, and zero on the spatial padding. Stacking these
$L=\prod_{m<M}\tilde N_m$ fiber values into $\vect{b}$ gives
$[\bar{\tX}^\star]_{(M)}=\ones\vect{b}^\top$, $\norm{\bar{\tX}^\star}^2=\tilde N_M\norm{\vect{b}}^2$,
and $\mU_M[\bar{\tX}^\star]_{(M)}=\sqrt{\tilde N_M}\,\vect{v}\vect{b}^\top$. Since modes
$1,\ldots,M-1$ act within each slice of mode $M$ and keep its norm, slice $j$ of
$\Uop(\bar{\tX}^\star)$ has $L$ entries and squared norm
$\tilde N_M|v_j|^2\norm{\vect{b}}^2=|v_j|^2\norm{\bar{\tX}^\star}^2$. Keeping a slice $j^\star$
with $|v_{j^\star}|^2=\kappa$ leaves
$d_L(\bar{\tX}^\star;\Uop)^2\le\sum_{j\ne j^\star}|v_j|^2\norm{\bar{\tX}^\star}^2
=(1-\kappa)\norm{\bar{\tX}^\star}^2$, which with \eqref{supp:ksplit} proves \eqref{eq:meanbudget}.

For the QFT circuit \eqref{eq:qft} at any phases, $\ones/\sqrt{\tilde N_M}$ is the $n_M$-fold
Kronecker product of $(1,1)^\top/\sqrt2$; each $\vect{H}$ maps $(1,1)^\top/\sqrt2$ to $(1,0)^\top$,
on which the controlled phases act as $1$, so $\vect{v}=(1,0,\ldots,0)^\top$ and $\kappa=1$. By
contrast, classes~(c) and~(h) and the dense reference each contain $\vect{I}_{\tilde N_M}$, for
which $\kappa=1/\tilde N_M$.
\end{proof}

\section{Experimental Details}
\label{supp:protocol}
\begin{table*}[!t]
\caption{The rows run on ABIDE C-PAC beside the same rows on ABIDE NIAK:
$e_F$ and NRMSE (standard scale, units of $10^{-3}$), the mean over the \CmpScansCpac{} test
subjects. As in \cref{tab:subjects}, with bold and underline ranked among these rows.}
\label{tab:cpac}
\centering\footnotesize
\setlength{\tabcolsep}{3.5pt}
\begin{tabular}{@{}l*{12}{c}@{}}
\toprule
 & \multicolumn{6}{c}{ABIDE NIAK} & \multicolumn{6}{c}{ABIDE C-PAC} \\
\cmidrule(lr){2-7}\cmidrule(l){8-13}
 & \multicolumn{3}{c}{$e_F$} & \multicolumn{3}{c}{NRMSE ($10^{-3}$)} & \multicolumn{3}{c}{$e_F$} & \multicolumn{3}{c}{NRMSE ($10^{-3}$)} \\
\cmidrule(lr){2-4}\cmidrule(lr){5-7}\cmidrule(lr){8-10}\cmidrule(l){11-13}
observed fraction $s$ & 10\% & 30\% & 50\% & 10\% & 30\% & 50\% & 10\% & 30\% & 50\% & 10\% & 30\% & 50\% \\
\midrule
\multicolumn{13}{@{}l}{Fitted to the scan alone} \\
\multicolumn{13}{@{}l}{\quad Low-rank models} \\
\qquad TMac~\cite{supp:xu2015tmac} & 0.696 & 0.345 & 0.215 & 8.31 & 3.70 & 1.92 & 0.911 & 0.760 & 0.672 & 22.57 & 16.72 & 12.52 \\
\qquad ATNN~\cite{supp:peng2025atnn} & 0.790 & 0.550 & 0.410 & 9.41 & 5.84 & 3.69 & \textbf{0.871} & \underline{0.726} & 0.666 & \textbf{21.51} & \underline{15.92} & 12.37 \\
\qquad t-CTV~\cite{supp:wang2023tctv} & \textbf{0.600} & \textbf{0.280} & \underline{0.152} & \textbf{7.13} & \underline{2.97} & \underline{1.36} & 0.924 & 0.747 & \underline{0.639} & 22.85 & 16.34 & \underline{11.84} \\
\addlinespace[2pt]
\multicolumn{13}{@{}l}{\quad \cref{alg:iht} under a fixed transform} \\
\qquad \textit{padded DCT-II} & 0.722 & 0.339 & 0.167 & 8.63 & 3.60 & 1.50 & 0.919 & 0.798 & 0.705 & 22.68 & 17.45 & 13.06 \\
\qquad \textit{(a) circuit at $\grvect{\theta}_0$} & 0.678 & 0.301 & 0.157 & 8.08 & 3.19 & 1.40 & 0.925 & 0.796 & 0.696 & 22.85 & 17.42 & 12.89 \\
\addlinespace[3pt]
\multicolumn{13}{@{}l}{Trained on the training subjects} \\
\multicolumn{13}{@{}l}{\quad Deep network} \\
\qquad 3-D U-Net & \underline{0.614} & 0.313 & 0.239 & \underline{7.30} & 3.30 & 2.13 & \underline{0.894} & \textbf{0.709} & \textbf{0.634} & \underline{22.14} & \textbf{15.55} & \textbf{11.75} \\
\addlinespace[2pt]
\multicolumn{13}{@{}l}{\quad \cref{alg:iht} under a trained transform} \\
\qquad \textit{(b) phases trained} & 0.667 & 0.295 & 0.154 & 7.98 & 3.13 & 1.38 & 0.922 & 0.791 & 0.690 & 22.80 & 17.34 & 12.82 \\
\qquad \textit{(c) gates freed} & 0.652 & \underline{0.289} & \underline{0.152} & 7.80 & 3.06 & \underline{1.36} & 0.928 & 0.794 & 0.694 & 22.90 & 17.38 & 12.86 \\
\qquad \textit{(h) DCT-IV gates freed} & 0.642 & \textbf{0.280} & \textbf{0.145} & 7.67 & \textbf{2.95} & \textbf{1.29} & 0.929 & 0.793 & 0.694 & 22.92 & 17.37 & 12.86 \\
\addlinespace[2pt]
\qquad dense unitary (reference) & 0.678 & 0.301 & 0.157 & 8.08 & 3.19 & 1.40 & 0.933 & 0.805 & 0.705 & 23.06 & 17.61 & 13.07 \\
\bottomrule
\end{tabular}
\end{table*}

\subsection{Data and Training Settings}
\label{supp:numbers}
\emph{Datasets and preprocessing.} Every scan is on a \SI{3}{\milli\metre} MNI grid.
COBRE~\cite{supp:bellec2015cobre} is the NIAK release 0.12, with \SI{6}{\milli\metre} smoothing, a
\SI{0.01}{\hertz} high-pass and nuisance regression without the global signal. ABIDE
NIAK~\cite{supp:dimartino2014abide,supp:craddock2013pcp} is the \texttt{nofilt\_moglobal} version of the
Preprocessed Connectomes Project, with the same smoothing and regression and no band-pass, whereas
ABIDE C-PAC is its \texttt{func\_minimal} version, with slice timing, motion correction and
registration alone, on $61\times73\times61$ voxels padded to $64\times128\times64$. The test
subjects of ABIDE are, at each of the four largest sites after quality control (NYU, UM\_1, USM
and UCLA\_1), the first four by ID whose NIAK scan has no frame removed. Both versions of ABIDE
hold the same frames, since the four initial frames kept by NIAK and dropped by C-PAC at three
sites are left out.

\emph{Motion scrubbing in COBRE.} The COBRE release stores only the frames retained after
scrubbing, so a stored scan jumps in time wherever a frame was removed. Ten subjects have no frame
removed among the first 128: the seven training and validation subjects and three test subjects.
The remaining test scans comprise that of~\cite{supp:nguyen2026krettah}, kept with all 146 stored
frames, and \CmpScansCobreAdded{} further controls added so that COBRE has as many test scans as
ABIDE NIAK. These controls are those outside the training and validation sets with the fewest
frames removed (ties broken by ID), named before any of them was scored; one lacks frames at its
start alone, which leaves no jump.

\emph{Training settings and implementation.} In \eqref{eq:objective}, the budgets are $k_1$, $k_2$
and $k_3$ at $0.05$, $0.15$ and $0.25$ of $\prod_mN_m$, together with $k_0=k_1-L$, where
$L=\prod_{m<M}\tilde N_m$ (\cref{sec:analysis-error}). Adam runs for \TrainSteps{} steps on the
phases at learning rate \TrainRate. Alternating minimization runs for \SweepsDense{} sweeps on the
dense reference, \SweepsPhases{} on the phases, and \SweepsGates{} on the freed gates of either
wiring; \cref{tab:sweeps} reports the sweeps selected by validation. Each circuit is applied in
the experiments as its mode matrix $\mU_m$, which agrees with the gate product to machine
rounding, and exact ties in $\Hard_k$ are broken by index position. The \texttt{pdft}
package~\cite{supp:pdft} is available at \url{https://github.com/zazabap/pdft} and on PyPI
(\url{https://pypi.org/project/pdft/}); the experiment scripts and run records are available from
the authors on request.

\subsection{Baselines and Hyperparameter Tuning}
\label{supp:methods}
\emph{Baseline implementations.} The published solvers in \cref{tab:subjects} were selected from
an initial comparison of a wider set on one scan. Following their reference codes on fMRI data,
each solver centers at every step---subtracting the voxel means of the current iterate, fitting or
thresholding the residual, and adding the means back---so that the mean image does not dominate
the components. Every port reproduces its authors' code on a small tensor from the same start to
at least nine digits, and TT-IHT, which has no public code, follows its paper. Two departures are
by design: RTTC estimates the voxel means jointly within its TT representation, because fixing
them to their observed values stalls on their sampling error; ATNN, which is a three-way model,
treats each frame as a spatial map unfolded to $N_x\times N_yN_z$ and initializes from the
singular vectors of the voxel-mean completion rather than a Gaussian draw. The padded DCT-II was
specified before any run, and class~(g) of \cref{fig:family} is not trained. Because TT-IHT and
the proposed rows share the same IHT solver with two different projections, they compare the
underlying models directly.

\emph{Calibration and grid selection.} Every hyperparameter grid, including those of the proposed
rows, is constructed to bracket the method's best setting on each dataset. The tuned parameters
are the ranks of TMac, MPCA, RTTC and TT-IHT, the penalty of TNN, the penalty and transform column
count of ATNN, and the penalty, differencing directions and transform of t-CTV; the 3-D U-Net has
none. Calibration uses one training subject on COBRE and the fifth qualifying NYU subject on
ABIDE. At each $s$, parameters are searched on a logarithmic scale spanning the authors' defaults,
recommended ranges, and a factor of 10 beyond each end, scored by $e_F$ on the missing entries of
that calibration scan (which is never part of the test evaluation). Any method that improves by
more than 1\% from $K=300$ to $2K$ steps is allotted $2K$ steps. The resulting 8-point test grid
spans the calibration optima across $s$ with one point beyond each end; if held-out selection on a
test scan hits a boundary point, two further points are added on that side and the method is rerun
on that dataset. Methods with built-in stopping rules retain them, and the centered solvers run in
single precision, which agreed with double precision to within $10^{-4}$ relative $e_F$ on the
scan where both were tested.

\subsection{Unsmoothed Data and Comparison With t-CTV}
\label{supp:tctv}
\emph{ABIDE C-PAC.} \Cref{tab:cpac} compares the methods on ABIDE C-PAC (which has neither spatial
smoothing nor temporal filtering) alongside the same rows on ABIDE NIAK over the same
\CmpScansCpac{} test subjects and frames. Each version uses its own calibrated grids and is
trained on its own five training subjects, with the phases~(b) trained by alternating minimization
on C-PAC. Without spatial smoothing, no proposed row leads the best low-rank row on any subject.

\emph{Comparison with t-CTV.} t-CTV~\cite{supp:wang2023tctv} is calibrated and selected under the same
protocol as every other baseline. Across COBRE's test scans, its mean $e_F$ is
\CmpTctvFluctCobreTen, \CmpTctvFluctCobreThirty{} and \CmpTctvFluctCobreFifty{} at $s=0.1$, $0.3$
and $0.5$, with mean NRMSE \CmpTctvNrmseCobreTen, \CmpTctvNrmseCobreThirty{} and
\CmpTctvNrmseCobreFifty{} in the units of \cref{tab:subjects}; its results on ABIDE NIAK and ABIDE
C-PAC appear in \cref{tab:cpac}.

\subsection{Zero-Padding, Late Sweeps, and Error-Bound Measurements}
\label{supp:ablation}
\label{supp:sweeps}
\label{supp:checks}
\begin{table}[!t]
\caption{Completions by \cref{alg:iht} on the running scan under four fixed bases, one mask per $s$,
each at its best $k$ of \KGridN{} values in $\KLow$--$\KHigh$: $e_F$, lower is better.}
\label{tab:ablation}
\centering\footnotesize
\begin{tabular}{@{}lccc@{}}
\toprule
 & $s=0.1$ & $s=0.3$ & $s=0.5$ \\
\midrule
DFT, native & \DftFluctTen & \DftFluctThirty & \DftFluctFifty \\
DFT, zero-padded (circuit at $\grvect{\theta}_0$) & \QftFluctTen & \QftFluctThirty & \QftFluctFifty \\
DCT-II, native & \DctFluctTen & \DctFluctThirty & \DctFluctFifty \\
DCT-II, zero-padded & \DctPadFluctTen & \DctPadFluctThirty & \DctPadFluctFifty \\
\bottomrule
\end{tabular}
\end{table}
\begin{table}[!t]
\caption{The runs of \cref{fig:training}, measured again at the kept sweep and at the last: $J$,
and $e_F$ after 10 steps of \cref{alg:iht} as the mean over the three $s$, on the training and on
the validation tensors. Reset is the validation $e_F$ of the last transform with the blocks of the
two zero-padded modes set back to $\grvect{\theta}_0$, and $\zeta_m$ is the split of
\eqref{supp:splitindex}. The reference is the dense unitary.}
\label{tab:sweeps}
\centering\footnotesize
\setlength{\tabcolsep}{2.6pt}
\begin{tabular}{@{}l*{8}{c}@{}}
\toprule
 & & \multicolumn{2}{c}{$J$} & \multicolumn{3}{c}{$e_F$} & \multicolumn{2}{c}{split} \\
\cmidrule(lr){3-4}\cmidrule(lr){5-7}\cmidrule(l){8-9}
 & sweep & train. & valid. & train. & valid. & reset & $\zeta_x$ & $\zeta_z$ \\
\midrule
\multicolumn{9}{@{}l}{COBRE} \\
\quad $\grvect{\theta}_0$ & 0 & 0.0634 & 0.0625 & 0.506 & 0.503 & & 0.00 & 0.00 \\
\addlinespace[1pt]
\quad \textit{(c)} & 39 & 0.0617 & 0.0631 & 0.458 & 0.458 &  & 0.00 & 0.00 \\
 & 150 & 0.0585 & 0.0595 & 0.484 & 0.485 & 0.459 & 0.12 & 0.03 \\
\addlinespace[1pt]
\quad \textit{(h)} & 37 & 0.0594 & 0.0630 & 0.448 & 0.453 &  & 0.00 & 0.00 \\
 & 150 & 0.0523 & 0.0557 & 0.487 & 0.491 & 0.457 & 0.39 & 0.03 \\
\addlinespace[1pt]
\quad reference & 1 & 0.0558 & 0.0584 & 0.480 & 0.484 &  & 0.08 & 0.02 \\
 & 20 & 0.0379 & 0.0427 & 0.714 & 0.719 & 0.503 & 1.00 & 1.00 \\
\addlinespace[3pt]
\multicolumn{9}{@{}l}{ABIDE NIAK} \\
\quad $\grvect{\theta}_0$ & 0 & 0.0957 & 0.0964 & 0.542 & 0.542 & & 0.00 & 0.00 \\
\addlinespace[1pt]
\quad \textit{(c)} & 54 & 0.0950 & 0.0964 & 0.503 & 0.503 &  & 0.00 & 0.00 \\
 & 150 & 0.0698 & 0.0717 & 0.650 & 0.639 & 0.502 & 0.55 & 0.68 \\
\addlinespace[1pt]
\quad \textit{(h)} & 55 & 0.0939 & 0.0962 & 0.498 & 0.499 &  & 0.00 & 0.00 \\
 & 150 & 0.0644 & 0.0665 & 0.666 & 0.651 & 0.498 & 0.73 & 0.67 \\
\addlinespace[1pt]
\quad reference & 0 & 0.0957 & 0.0964 & 0.542 & 0.542 &  & 0.00 & 0.00 \\
 & 20 & 0.0682 & 0.0725 & 0.753 & 0.755 & 0.545 & 1.00 & 1.00 \\
\bottomrule
\end{tabular}
\end{table}

\emph{Effect of zero-padding.} \Cref{tab:ablation} compares \cref{alg:iht} on the running scan
under the DFT and the DCT-II at the scan's native dimensions and after zero-padding (the two
zero-padded rows correspond to the fixed-transform rows of \cref{tab:subjects}, reported there as
test-set means). Zero-padding substantially lowers $e_F$ for both bases at every $s$.

\emph{Late-sweep degradation on zero-padded modes.}
\Cref{tab:sweeps} evaluates the runs of \cref{fig:training} at the validation-selected sweep and
at the final sweep, measuring $e_F$ on the training tensors as well. From the kept sweep to the
last, $J$ decreases on both the training and validation tensors while $e_F$ rises on both.

This rise originates in the two zero-padded spatial modes, $x$ and $z$. Zero-padding sets to zero
the rows past $N_m$ in the mode-$m$ unfolding of every training tensor and of every iterate of
\cref{alg:iht}, and the solver crops the inverse transform back to $N_m$, so both $J$ and
\cref{alg:iht} access $\mU_m$ solely through its first $N_m$ columns
$\mU_m'\in\Complex^{\tilde N_m\times N_m}$, as in \eqref{supp:padblock}. Let $w_i\in[0,1]$ be the
squared norm of row $i$ of $\mU_m'$ (at most $1$ because row $i$ of $\mU_m$ has unit norm). Since
the $N_m$ columns of $\mU_m'$ have unit norm, $\sum_{i=1}^{\tilde N_m}w_i=\norm{\mU_m'}^2=N_m$.
Applying the Cauchy--Schwarz inequality $(\sum_i w_i)^2\le\tilde N_m\sum_i w_i^2$ on the left and
$w_i^2\le w_i$ on the right gives
\begin{equation}
  \sum_{i=1}^{\tilde N_m}w_i=N_m,\qquad
  \frac{N_m^2}{\tilde N_m}\le\sum_{i=1}^{\tilde N_m}w_i^2\le N_m,
  \label{supp:rows}
\end{equation}
with equality on the left when all rows have equal norm ($w_i=N_m/\tilde N_m$, as at
$\grvect{\theta}_0$) and on the right when $N_m$ rows have unit norm and the remaining
$\tilde N_m-N_m$ rows vanish, in which case $\mU_m'$ acts as a unitary transform of the native
size $N_m$. The normalized split index
\begin{equation}
  \zeta_m:=\frac{\sum_iw_i^2-N_m^2/\tilde N_m}{N_m-N_m^2/\tilde N_m}\in[0,1]
  \label{supp:splitindex}
\end{equation}
interpolates between these two regimes. In \cref{tab:sweeps}, $\zeta_m$ for the freed gates
remains near zero at the kept sweep and grows by the last---more strongly on ABIDE NIAK, where the
validation error rises more---whereas that of the dense reference reaches $1$. Concentrating a
mode-$m$ fiber onto $N_m$ rows instead of $\tilde N_m$ lowers the sparsity objective $J$, but
forfeits the completion benefit of zero-padding (\cref{tab:ablation}). Resetting the two
zero-padded blocks of the final transform to $\grvect{\theta}_0$ restores the validation $e_F$ to
$\grvect{\theta}_0$'s level or below in every run (reset in \cref{tab:sweeps}), whereas resetting
the other two blocks instead leaves the rise unchanged.

\emph{Error-bound measurements.} The quantities in \cref{thm:bound} are evaluated on the
completions of \cref{tab:subjects}, each refit at its selected $k$, with $\rho$, $\tau$ and
$\alpha$ computed in double precision from the solver's padded iterate and the extension
$\tX^\star$ of \cref{sec:analysis-error} across the scans complete for every circuit class and $s$.
Across these completions, $\alpha$ lies between \AlphaLow{} and \AlphaHigh.

\end{document}